# Cavity-Frequency Dependence of Static Molecular Polarizabilities beyond Mean-Field QED

Kurt R. Brorsen, Department of Chemistry, University of Missouri, Columbia, Missouri 65211, United States (brorsenk@missouri.edu)

## Abstract

In quantum electrodynamics (QED) Hartree–Fock theory and in QED density-functional theory without electron–photon correlation, the cavity mode is a coherent state, and the cavity-induced change of the static polarizability does not depend on the cavity frequency. We show that this change is the zero-frequency limit of the exact change at any coupling strength, evaluated with a mean-field wave function. At second order in the coupling, its ratio to the exact change is therefore a product of two factors, an electron-correlation error and the missing dependence on the cavity frequency. In the exact ground state, this dependence is given at any coupling strength by the change of the vacuum-field squeezing caused by a static field, which a coherent state cannot describe. For the hydrogen atom, where only the second factor remains, QED Hartree–Fock overestimates the exact change by a factor of 1.5 at a cavity frequency of 2 eV. QED coupled-cluster results for six molecules, from water to *p*-nitroaniline, show that the magnitude of the change decreases with the cavity frequency. At 0.1 eV, a cavity frequency of vibrational strong coupling, their electronic change is within 4% of its zero-frequency limit, whereas at visible and ultraviolet frequencies both factors contribute, and the mean-field error can change sign.

## I. Introduction

Strong coupling between molecules and the quantized electromagnetic field of an optical cavity can modify chemical reactivity and molecular properties.[1–6] The experiments differ widely in the frequency of the cavity mode. In vibrational strong coupling, the cavity mode is resonant with a molecular vibration in the infrared. As an example, Thomas and coworkers coupled vibrations at 842, 1110, and 1250 $cm^{-1}$ (0.10–0.16 eV) to change the selectivity of a reaction.[2] In electronic strong coupling, the cavity mode is resonant with an electronic transition in the visible or ultraviolet, such as the absorption of a merocyanine at 560 nm (2.2 eV) in the experiment of Hutchison and coworkers.[1] The cavity frequency therefore differs by more than an order of magnitude between experiments, and a rigorous predicted change of a molecular property requires the dependence on the cavity frequency.

*Ab initio* quantum electrodynamics (QED) methods, which treat the electrons and the cavity mode on an equal footing can predict such changes.[7–15] In QED Hartree–Fock (QED-HF) theory, the wave function is a product of a Slater determinant and a coherent state of the cavity mode.[8] QED coupled-cluster (QED-CC) theory includes electron correlation and the correlation between the electrons and the photons,[8–10] and QED density-functional theory (QEDFT) describes both types of correlation using an exchange–correlation functional.[7,14] When this functional contains no electron–photon part, the cavity mode is again a coherent state, and we refer to QED-HF and to QEDFT at this level as mean-field QED.[16]

Among the molecular properties that a cavity can change, the static polarizability governs how a molecule responds to applied fields and to neighbor molecules. It determines the induction contribution to the interactions between molecules, which have been predicted to change inside a cavity,[17,18] and its dependence on the nuclear coordinates determines nonresonant Raman intensities.[19] A recent study related the cavity-induced changes of noncovalent interactions to a redistribution of the electron density and proposed that they result from the accompanying change of the molecular polarizability along the intermolecular axis.[20] Static and dynamic polarizabilities in a cavity have been computed with QED-HF and QEDFT, and first hyperpolarizabilities with QED-HF.[16,21,22] Polarizabilities have also been obtained with the cavity Born–Oppenheimer Hartree–Fock ansatz under vibrational strong coupling[23,24] and, for collective coupling, from an analytic model of harmonic molecules.[25]

In mean-field QED, the predicted change of the static polarizability does not depend on the cavity frequency. At a fixed coupling strength, the QED-HF energy is independent of the cavity frequency,[26–28] and the same is true for the static polarizabilities from QED-HF and mean-field QEDFT.[16] These methods thus predict the same change for an infrared cavity and for an ultraviolet cavity of the same coupling strength.

In contrast, correlated and exact calculations depend on the cavity frequency. The molecule couples to the cavity mode through two terms of the Hamiltonian, a bilinear coupling of the molecular dipole to the cavity field, through which the molecule and the cavity mode exchange photons, and the dipole self-energy (DSE). At second order in the coupling strength, the energy depends on the cavity frequency through the bilinear coupling, which can be thought of as screening the DSE.[29] The DSE favors a reduced polarizability, whereas the bilinear coupling, which scales with the cavity frequency, has the opposite tendency.[30] Calculations with QED-CC and with QEDFT in the photon optimized effective potential showed that the polarizabilities of $H_2$ and $(H_2)_2$ decrease inside the cavity, at one cavity frequency per system.[17] Recently, the static polarizabilities of $H_2$, LiH, and He with QED full configuration interaction were computed at two cavity frequencies per system and it was found that the change comes from a competition between the DSE and photon exchange whose balance depends on the cavity frequency.[31] However, it has not been determined how the frequency-independent mean-field change relates to the exact change, and therefore at which cavity frequencies mean-field predictions are accurate. Moreover, with one or two cavity frequencies per system, these studies could not show how the change varies between the infrared and the ultraviolet.

In this work, we explain the mean-field result and determine the frequency dependence of the change. We show that the mean-field change is the zero-frequency limit of the exact change at any coupling strength, evaluated with a mean-field wave function. At second order in the coupling strength, the ratio of the mean-field to the exact change is therefore a product of two factors, an electron-correlation error in the field dependence of the dipole variance, which can have either sign, and the missing frequency dependence, which grows with the cavity frequency. In the exact ground state, this frequency dependence is given at any coupling strength by the change of vacuum-field squeezing caused by a static field, where squeezing denotes the reduction of the fluctuations of the vector potential below their vacuum value. A coherent state of the cavity mode is not squeezed, and the mean-field static polarizability therefore cannot depend on the cavity frequency.

The second-order results follow from writing the change as an integral over imaginary frequencies of the second hyperpolarizability of the isolated molecule, in which the cavity frequency enters only through a weight function. Integrals of this form are known from the theory of intermolecular interactions. The dispersion contribution to the polarizability of an atom in a pair is an integral of its second hyperpolarizability weighted by the response of the partner,[32–36] and in the cavity the photon mode takes the place of the partner. Lenk and coworkers derived the corresponding expression for an interacting solid in a single-mode cavity and applied it to model Hamiltonians.[37] To our knowledge, it has not been related to mean-field QED or evaluated for a molecule. Here, we show that the mean-field change is its zero-frequency limit, and we evaluate it exactly for the hydrogen atom and, within finite basis sets, for $H_2$, $HeH^+$, LiH, and BH at cavity frequencies between 0.5 and 27.2 eV.

Exact results are limited to small molecules due to computational expense. We therefore use QED-CC theory with single and double electronic excitations (QED-CCSD) to reproduce the exact second-order change of LiH and BH, and then use it to compare QED-HF with correlated results for six molecules, from water to *p*-nitroaniline. The magnitude of the correlated change decreases with the cavity frequency for every molecule and component. At 0.1 eV, in the range of vibrational strong coupling, the electronic change is within a few percent of its zero-frequency limit, whereas at the visible frequencies of electronic strong coupling the mean-field error changes size and, for some components, sign.

## II. Theory

### A. Hamiltonian and polarizability

We assume a molecule with fixed nuclei that interacts with a single cavity mode of frequency $\omega$ and a coupling vector $\boldsymbol{\lambda} = \lambda\hat{\boldsymbol{\lambda}}$, where $\lambda$ is the coupling strength and $\hat{\boldsymbol{\lambda}}$ is the polarization of the mode. Within the dipole approximation and in the length gauge, the Pauli–Fierz Hamiltonian[13,14,38] is

$$\hat{H} = \hat{H}_e + \omega \hat{b}^\dagger \hat{b} - \sqrt{\frac{\omega}{2}}\, \lambda \hat{D}\, (\hat{b}^\dagger + \hat{b}) + \frac{\lambda^2}{2} \hat{D}^2, \tag{1}$$

where $\hat{H}_e$ is the electronic Hamiltonian, $\hat{b}^\dagger$ and $\hat{b}$ are the creation and annihilation operators of the cavity mode, and $\hat{D} = \hat{\boldsymbol{\lambda}} \cdot \hat{\mathbf{d}}$ is the component of the molecular dipole operator along the polarization. The third term is the bilinear coupling, and the last term is the DSE. The coupling strength is set by the effective quantization volume $V$ of the mode, $\lambda = (4\pi/V)^{1/2}$ in atomic units.[8] For example, $\lambda = 0.05$ a.u. corresponds to $V \approx 0.74$ $nm^3$, and mode volumes below 1 $nm^3$ have been reported for plasmonic picocavities.[39]

A static electric field $\mathbf{F}$ adds $-\mathbf{F} \cdot \hat{\mathbf{d}}$ to $\hat{H}$, and the static polarizability is $\alpha_{ij} = -\partial^2 E_0 / \partial F_i\, \partial F_j$ evaluated at $\mathbf{F} = 0$, where $E_0(\mathbf{F})$ is the ground-state energy. We denote by $\delta\alpha_{ij}(\omega)$ the term of second order in $\lambda$ of the change $\alpha_{ij} - \alpha_{0,ij}$, where $\alpha_0$ is the polarizability of the isolated molecule, and write $\delta\alpha$ when the field and the polarization point along the same axis. We vary $\omega$ at fixed $\lambda$, that is, at a fixed mode volume, because this is the condition under which the mean-field energy and polarizability do not depend on the cavity frequency.[16,26] Because $\delta\alpha$ scales as $\lambda^2$, the ratios of second-order changes discussed below do not depend on the coupling strength. For a cavity whose coupling strength varies with its frequency, the change follows from $\delta\alpha/\lambda^2$, which depends on $\omega$ alone, and the coupling strength at each frequency.

This definition of the polarizability includes the response of the cavity mode to the static field. In the ground state of Eq. (1), the expectation value of the photon coordinate $(\hat{b}^\dagger + \hat{b})/\sqrt{2}$ is $\lambda\langle\hat{D}\rangle/\sqrt{\omega}$, so the cavity mode is displaced in proportion to the dipole moment of the molecule along the polarization. When a static field induces a dipole moment, the displacement follows it, and the resulting state is a static equilibrium in which the transverse electric field vanishes.[38] Several published polarizabilities refer instead to a photon displacement that is held at its value without the field, for instance the polarizabilities of harmonic molecules in a dilute ensemble[25] and the screening factor $(1 + \lambda^2\alpha)^{-1}$ of the dipole response.[40] With the displacement held fixed, the DSE opposes the induced dipole moment, and for a single molecule the polarizability along $\hat{\boldsymbol{\lambda}}$ is smaller than the one defined here by $\lambda^2 \alpha_{0,\lambda\lambda}^2$ at second order, at every cavity frequency (Sec. S7). In the cavity Born–Oppenheimer approximation, the photon coordinate is a fixed parameter of the electronic problem, and at its value without the field the electronic Hamiltonian does not depend on the cavity frequency. The polarizabilities obtained in this approximation from Hartree–Fock linear response[24] and from perturbation theory[19] therefore correspond to the fixed displacement in the limit $\omega \to 0$ (Sec. S7), as do the “DSE only” polarizabilities of Zalialiutdinov and Solovyev.[31] These differences have to be taken into account when the changes reported here are compared with these works.

## B. Exact second-order change

To see how the cavity frequency enters the polarizability, we expand the ground-state energy in a static field in powers of the coupling strength, $E_0(\mathbf{F}) = E_0^{(0)}(\mathbf{F}) + E^{(2)}(\mathbf{F}) + O(\lambda^4)$, where $E_0^{(0)}(\mathbf{F})$ is the energy of the isolated molecule in the field. Both coupling terms of Eq. (1) contribute to $E^{(2)}(\mathbf{F})$. The DSE contributes its expectation value in the ground state $|0\rangle$ of the isolated molecule,

$$E_{\mathrm{DSE}} = \frac{\lambda^2}{2} \langle 0|\hat{D}^2|0\rangle = \frac{\lambda^2}{2} \left[ \langle \hat{D} \rangle^2 + \sum_{k>0} |D_{k0}|^2 \right], \tag{2}$$

and the bilinear coupling contributes at second order of perturbation theory, through intermediate states in which the molecule is in the state $|k\rangle$ and the cavity mode contains one photon,

$$E_{\mathrm{bil}} = -\frac{\lambda^2}{2} \left[ \langle \hat{D} \rangle^2 + \sum_{k>0} |D_{k0}|^2 \frac{\omega}{\Delta E_k + \omega} \right]. \tag{3}$$

Here, $D_{k0} = \langle k|\hat{D}|0\rangle$, and $|k\rangle$ and $\Delta E_k$ are the eigenstates and excitation energies of $\hat{H}_e - \mathbf{F} \cdot \hat{\mathbf{d}}$. The first terms of Eqs. (2) and (3) cancel, because the photon mode is displaced so as to follow the mean dipole moment of the molecule. The sum of the remaining terms is

$$E^{(2)}(\mathbf{F}) = \frac{\lambda^2}{2} \sum_{k>0} |D_{k0}|^2 \frac{\Delta E_k}{\Delta E_k + \omega}, \tag{4}$$

which is equivalent to the sum-over-states expression of Haugland et al.[29] For each excited state, the bilinear coupling thus removes the fraction $\omega/(\Delta E_k + \omega)$ of the DSE. This fraction vanishes for $\omega \to 0$ and tends to 1 for $\omega \to \infty$, where the cavity has no effect at this order. At small cavity frequencies, it is linear in $\omega/\Delta E_k$, because the photon of the intermediate state adds $\omega$ to the energy denominator, whereas the dynamic polarizability depends on $(\omega/\Delta E_k)^2$. The cavity frequency can therefore change $E^{(2)}$ below the first excitation energy of the molecule.

Equation (4) can be written in terms of a response function of the isolated molecule. With its polarizability at imaginary frequency, $\alpha_{\lambda\lambda}(i\nu; \mathbf{F}) = 2 \sum_{k>0} \Delta E_k |D_{k0}|^2 / (\Delta E_k^2 + \nu^2)$, the second-order energy is

$$E^{(2)}(\mathbf{F}) = \frac{\lambda^2}{2\pi} \int_0^\infty K(\nu)\, \alpha_{\lambda\lambda}(i\nu; \mathbf{F})\, d\nu,$$

$$K(\nu) = \frac{\nu^2}{\nu^2 + \omega^2}, \tag{5}$$

which is the single-mode form of the second-order energy in fluctuation–dissipation functionals of QEDFT.[41–43] In Eq. (5), the molecule enters only through $\alpha_{\lambda\lambda}(i\nu; \mathbf{F})$, and the cavity frequency enters only through the kernel $K(\nu)$, as in the Casimir–Polder energy of an atom near a body.[44,45] Because the static polarizability is the second derivative of the energy with respect to the field, differentiating Eq. (5) twice gives the second-order change,

$$\delta\alpha_{ij}(\omega) = -\frac{\lambda^2}{2\pi} \int_0^\infty K(\nu)\, \gamma_{\lambda\lambda ij}(-i\nu; i\nu, 0,0)\, d\nu, \tag{6}$$

where $\gamma_{\lambda\lambda ij}(-i\nu; i\nu, 0,0) = \partial^2 \alpha_{\lambda\lambda}(i\nu; \mathbf{F}) / \partial F_i\, \partial F_j$ at $\mathbf{F} = 0$ is the second hyperpolarizability of the isolated molecule, with the two dynamic indices along $\hat{\boldsymbol{\lambda}}$ and the two static indices along the field.[35] It describes how a static field changes the dynamic polarizability of the molecule. Equation (6) is the single-molecule case of the expression of Lenk et al.[37] and the cavity analog of the dispersion contribution to the polarizability of an atom in a pair.[34,35]

The kernel rises from 0 at $\nu = 0$ to 1 at $\nu \gg \omega$, so it removes the part of the integrand below $\nu \approx \omega$, and it decreases with $\omega$ at every $\nu$. Whenever $\gamma_{\lambda\lambda ij}(-i\nu; i\nu, 0,0)$ has a single sign, the magnitude of the change therefore decreases with the cavity frequency. We describe this decrease by the ratio $\xi(\omega) = \delta\alpha(\omega)/\delta\alpha(0)$, which falls from 1 at $\omega = 0$. Expanding Eq. (4) for $\omega$ below all excitation energies gives the change at small cavity frequencies (Sec. S3),

$$\delta\alpha_{ij}(\omega) = \delta\alpha_{ij}(0) + \frac{\lambda^2}{4}\, \gamma_0\, \omega + O(\omega^2), \tag{7}$$

where $\gamma_0 = \gamma_{\lambda\lambda ij}(0; 0,0,0)$ is the static second hyperpolarizability. The initial slope of the change is thus fixed by a static property of the isolated molecule.[46] Dividing by $\delta\alpha(0)$ gives $\xi(\omega) = 1 - 2\omega/E_\gamma + O(\omega^2)$ with $E_\gamma = -8\, \delta\alpha(0)/(\lambda^2 \gamma_0)$, so that $E_\gamma/2$ is the cavity frequency at which the linear term alone would cancel the change.

## C. Zero-frequency limit

We now relate the frequency-independent mean-field change to Eq. (6). In the limit $\omega \to 0$, the kernel is $K(\nu) = 1$ at every $\nu$, and the integral in Eq. (5) is fixed by the fluctuation–dissipation theorem,[35,47] $\pi^{-1} \int_0^\infty \alpha_{\lambda\lambda}(i\nu; \mathbf{F})\, d\nu = \langle \delta\hat{D}^2 \rangle_{\mathbf{F}}$, where $\delta\hat{D} = \hat{D} - \langle \hat{D} \rangle_{\mathbf{F}}$ describes the fluctuations of the dipole moment away from its mean value, and $\langle \delta\hat{D}^2 \rangle_{\mathbf{F}}$ is the dipole variance of the isolated molecule in the field. The second-order energy then reduces to $(\lambda^2/2)\langle \delta\hat{D}^2 \rangle$,[29] which is the DSE of the dipole fluctuations. The zero-frequency limit of the change therefore reads

$$\delta\alpha_{ij}(0) = -\frac{\lambda^2}{2}\, \frac{\partial^2 \langle \delta\hat{D}^2 \rangle_{\mathbf{F}}}{\partial F_i\, \partial F_j}. \tag{8}$$

Equation (8) contains no photonic quantity. In this limit, the bilinear coupling removes only the mean dipole moment from the DSE, and the change of the polarizability measures how a static field alters the dipole fluctuations of the isolated molecule.

In QED-HF theory, the wave function is a product of a Slater determinant and a coherent state of the photon mode. In the coherent-state basis, the dipole operator is shifted by its expectation value, and the QED-HF energy is $\langle \hat{H}_e \rangle + (\lambda^2/2)\langle \delta\hat{D}^2 \rangle$, evaluated with the determinant, which does not depend on the cavity frequency.[8,16] Because this energy is variational in the orbitals, the change of the determinant caused by the coupling enters the energy only at fourth order in $\lambda$. To second order in $\lambda$, the QED-HF change is therefore

$$\delta\alpha_{ij}^{\text{QED-HF}} = -\frac{\lambda^2}{2} \frac{\partial^2 \langle \delta\hat{D}^2 \rangle_{\mathbf{F}}^{\text{HF}}}{\partial F_i \, \partial F_j}, \tag{9}$$

where $\langle \delta\hat{D}^2 \rangle_{\mathbf{F}}^{\text{HF}}$ is the dipole variance of the Hartree–Fock determinant of the isolated molecule in the field. Equation (9) is Eq. (8) with the Hartree–Fock variance in place of the exact one. The same holds for mean-field QEDFT with the Kohn–Sham determinant. The frequency-independent static polarizabilities found by DePrince and Yuwono[16] are thus the zero-frequency limit of Eq. (6), evaluated with a mean-field dipole variance. In contrast, the dynamic QED-HF polarizability depends on the cavity frequency through the response of the photon mode at the frequency of the applied field,[21] and this dependence vanishes in the static limit.

Dividing Eq. (9) by the exact change writes their ratio as a product of two factors,

$$\frac{\delta\alpha^{\text{QED-HF}}}{\delta\alpha(\omega)} = \frac{\delta\alpha^{\text{QED-HF}}}{\delta\alpha(0)} \times \frac{1}{\xi(\omega)}. \tag{10}$$

The first factor is the ratio of the Hartree–Fock to the exact second derivative of the dipole variance with respect to the field. It measures the electron-correlation error in the field dependence of the variance and can be larger or smaller than 1. The second factor is 1 at $\omega = 0$ and grows with $\omega$ when the hyperpolarizability has a single sign. It is the frequency dependence that a coherent state of the photon mode leaves out, and it comes from the correlation between the electrons and the photon mode, because the intermediate states of Eq. (3) contain one photon. However, according to Eq. (6), it is fixed by a property of the isolated molecule, its second hyperpolarizability at imaginary frequencies. The two factors can therefore be assessed separately, the first from the dipole variance of the isolated molecule in a static field and the second from its response at imaginary frequencies.

Equation (10) holds at second order in the coupling strength. In the exact ground state and at any coupling strength, the frequency dependence of the polarizability follows from the change of vacuum-field squeezing caused by a static field. A state of the cavity mode is squeezed when the fluctuations of one field quadrature are smaller than in the vacuum. For the Hamiltonian of Eq. (1), the relevant quadrature is $\hat{P} = i(\hat{b}^\dagger - \hat{b})/\sqrt{2}$, which is proportional to the vector potential and has the vacuum variance 1/2. The derivative of the ground-state energy of Eq. (1) with respect to the cavity frequency at fixed coupling[48] equals $\langle \delta\hat{P}^2 \rangle - 1/2$,[49] so the energy decreases with the cavity frequency at a rate given by the amount of vacuum-field squeezing, $s = 1/2 - \langle \delta\hat{P}^2 \rangle$. Because the static field enters only the electronic part of the Hamiltonian, this relation holds in every static field, and differentiating it twice with respect to the field gives

$$\left(\frac{\partial \alpha_{ij}}{\partial \omega}\right)_{\boldsymbol{\lambda}} = -\frac{\partial^2 \langle \delta \hat{P}^2 \rangle_{\mathbf{F}}}{\partial F_i \, \partial F_j} \tag{11}$$

at any $\lambda$ and $\omega$ (Sec. S7). Equation (11) holds for the exact ground state and for a variational state whose energy is stationary with respect to a squeezing of the cavity mode, such as the product of a Slater determinant and a coherent state. According to Eq. (11), the polarizability of such a state depends on the cavity frequency only if a static field changes the squeezing of the vacuum field. A coherent state has $\langle \delta \hat{P}^2 \rangle = 1/2$ in every field, so the mean-field static polarizability cannot depend on the cavity frequency, in agreement with the result of DePrince and Yuwono.[16] In the exact ground state, the squeezing changes with the field, and for LiH at $\lambda = 0.05$ a.u. the two sides of Eq. (11), computed independently, agree to within about $10^{-6}$ of their value (Table S11). To our knowledge, Eq. (11) has not been stated before.

Both factors of Eq. (10) have counterparts at any coupling strength. For $\omega \to 0$ at fixed $\boldsymbol{\lambda}$, the exact ground-state energy approaches the minimum of $\langle \hat{H}_e - \mathbf{F} \cdot \hat{\mathbf{d}} \rangle + (\lambda^2/2) \langle \delta \hat{D}^2 \rangle$ over all electronic states (Sec. S7), which is the energy of the cavity Born–Oppenheimer approximation at the optimal photon displacement,[26,29] and QED-HF minimizes the same expression over Slater determinants. The QED-HF polarizability is therefore the Hartree–Fock approximation to the zero-frequency limit $\alpha_{ij}(0)$ of the exact polarizability, provided that the minimum over all electronic states is not degenerate. Integrating Eq. (11) from this limit gives

$$\alpha_{ij}(\omega) = \alpha_{ij}(0) + \int_0^{\omega} \frac{\partial^2 s(\omega'; \mathbf{F})}{\partial F_i \, \partial F_j} \, d\omega', \tag{12}$$

where $s(\omega'; \mathbf{F})$ is the amount of squeezing at the cavity frequency $\omega'$ in the field $\mathbf{F}$. The first term is the zero-frequency limit, which mean-field QED approximates, and the second term is the squeezing that a static field induces at lower cavity frequencies, which a coherent state lacks. At second order in $\lambda$, the two terms give the two factors of Eq. (10), with $\xi(\omega) = 1 + \delta\alpha(0)^{-1} \int_0^{\omega} (\partial^2 s / \partial F^2) \, d\omega'$.

A mean-field method that goes beyond a single coherent state can depend on the cavity frequency. In strong coupling QED-HF (SC-QED-HF),[12,27] each orbital of the basis that diagonalizes $\hat{D}$ is dressed with its own coherent state, so that the displacement of the photon mode depends on the orbitals that the electrons occupy. To see how much of the frequency dependence this ansatz recovers, we derived its second-order change (Sec. S4). It depends on the cavity frequency, its zero-frequency limit is the QED-HF change of Eq. (9), and for a one-electron system it equals the exact change at every cavity frequency. SC-QED-HF therefore has the first factor of Eq. (10) in common with QED-HF and approximates the second factor, and we compare it with the exact change in Sec. IV B. The SC-QED-HF state has $\langle \delta \hat{P}^2 \rangle = 1/2$ in every field, so its frequency dependence does not satisfy Eq. (11) (Sec. S7).

## III. Computational details

Exact results were obtained for the hydrogen atom, $H_2$ at $R = 0.7414$ Å, $HeH^+$ at $R = 0.775$ Å, LiH at $R = 1.595$ Å, and BH at $R = 1.2324$ Å,[50] with the aug-cc-pVXZ and doubly augmented basis sets listed in Sec. S1.[51–55] For the hydrogen atom, Hartree–Fock theory is exact, so the hydrogen atom isolates the second factor of Eq. (10). $H_2$ and $HeH^+$ have two electrons, and LiH and BH, with four and six electrons, are molecules for which QED-CCSD is an approximation and exact calculations in augmented basis sets are still feasible. The cavity frequencies range from 0.5 to 27.2 eV. This range contains the visible and ultraviolet frequencies of electronic strong coupling and 12.7 eV, the cavity frequency at which Haugland and coworkers computed the polarizability of $H_2$,[17] and it extends to 27.2 eV (1 $E_h$) to show the approach to the limit of high cavity frequencies.

For the hydrogen atom, the exact change was evaluated from Eq. (4) in a basis of Laguerre functions, and its zero-frequency limit analytically with the method of Dalgarno and Lewis.[56] For the molecules, exact are full configuration interaction (FCI) calculations using a given basis set. Equation (4) was evaluated from the FCI eigenpairs ($H_2$, $HeH^+$) or in closed form with matrix-free FCI sigma vectors (LiH, BH), and the field derivatives were taken numerically, with five-point numerical gradients and Richardson extrapolation. The zero-frequency limits and the QED-HF values were obtained using the same five-point numerical gradients from the FCI and restricted Hartree–Fock dipole variances. Exact Pauli–Fierz polarizabilities at finite $\lambda$ were computed in the product space of FCI determinants and photon-number states.[57,58] The calculations were performed with PySCF[59,60] and our in-house Python codes.

The QED-HF and QED-CCSD calculations used the coherent-state basis.[8] We denote by QED-CCSD-2$n$ the truncation of the cluster operator that contains electronic single and double excitations, photon excitations up to $(\hat{b}^\dagger)^n$, and their products with the single and double excitations. In this notation, QED-CCSD-21 is the QED-CCSD-1 model of Haugland et al.,[8] and QED-CCSD-22 is the model of Refs. 61 and 62. The equations were derived with SpinAdaptedSecondQuantization.jl.[63] Polarizabilities were obtained from finite-field energies (Sec. S1). The second-order change was obtained from calculations at $\lambda = 0.025$ and 0.0125 a.u. by Richardson extrapolation, which removes the term of fourth order in $\lambda$, and calculations at $\lambda = 0.05$ a.u. served as an additional check. For LiH, for which the terms of higher order in $\lambda$ are large (Sec. S5), we used $\lambda = 0.01$ and 0.005 a.u.

For the comparisons of Sec. IV D, we chose six molecules that differ in their electronic structure. $H_2O$ and $CH_4$ are saturated molecules, formaldehyde contains a carbonyl group, ethylene and *s-trans*-1,3-butadiene are $\pi$ systems of increasing length, and *p*-nitroaniline is a molecule for which mean-field polarizabilities already have been calculated.[16] The second-order change was computed with QED-HF and QED-CCSD-21 in the aug-cc-pVTZ basis set for $H_2O$, $CH_4$, formaldehyde, and ethylene and in the aug-cc-pVDZ basis set for butadiene and *p*-nitroaniline, with the cavity polarization and the field along each symmetry-distinct axis. The cavity frequencies are 0.1, 0.25, and 0.5 eV in the infrared, 2 and 3 eV in the visible, 5 eV in the ultraviolet, and 12.7 eV for comparison with the exact results. The zero-frequency limit of the QED-CCSD-21 change was obtained by extrapolating the three infrared values to $\omega = 0$ (Sec. S6). The geometries are those of $H_2O$ and $CH_4$ of Ref. 64, the semi-experimental equilibrium structures of formaldehyde and ethylene,[65] the equilibrium structure of *s-trans*-1,3-butadiene,[66] and the *p*-nitroaniline geometry of DePrince and Yuwono[16] (Sec. S8). For *p*-nitroaniline, the two-electron integrals of QED-CC were density fitted (Sec. S6). The dependence of the results on the basis set was examined with the aug-cc-pVDZ basis set for the four smaller molecules and with the d-aug-cc-pVTZ basis set for $H_2O$ along its symmetry axis and for ethylene along the C=C bond (Sec. S6).

In a finite basis, the one-electron part of $\hat{D}^2$ can be evaluated as the square of the represented dipole operator ($d \cdot d$ form) or with quadrupole integrals (Q form).[21,27] The two forms differ by a one-electron operator that vanishes in a complete basis and does not involve the photon mode, so the Q form adds a frequency-independent term to $\delta\alpha_{ij}$. We use the $d \cdot d$ form, in which the DSE is the square of the operator that enters the bilinear coupling, so that Eqs. (2)–(4) hold in the finite basis. The frequency-independent term of the Q form is given in Sec. S1.

# IV. Results

## A. Hydrogen Atom

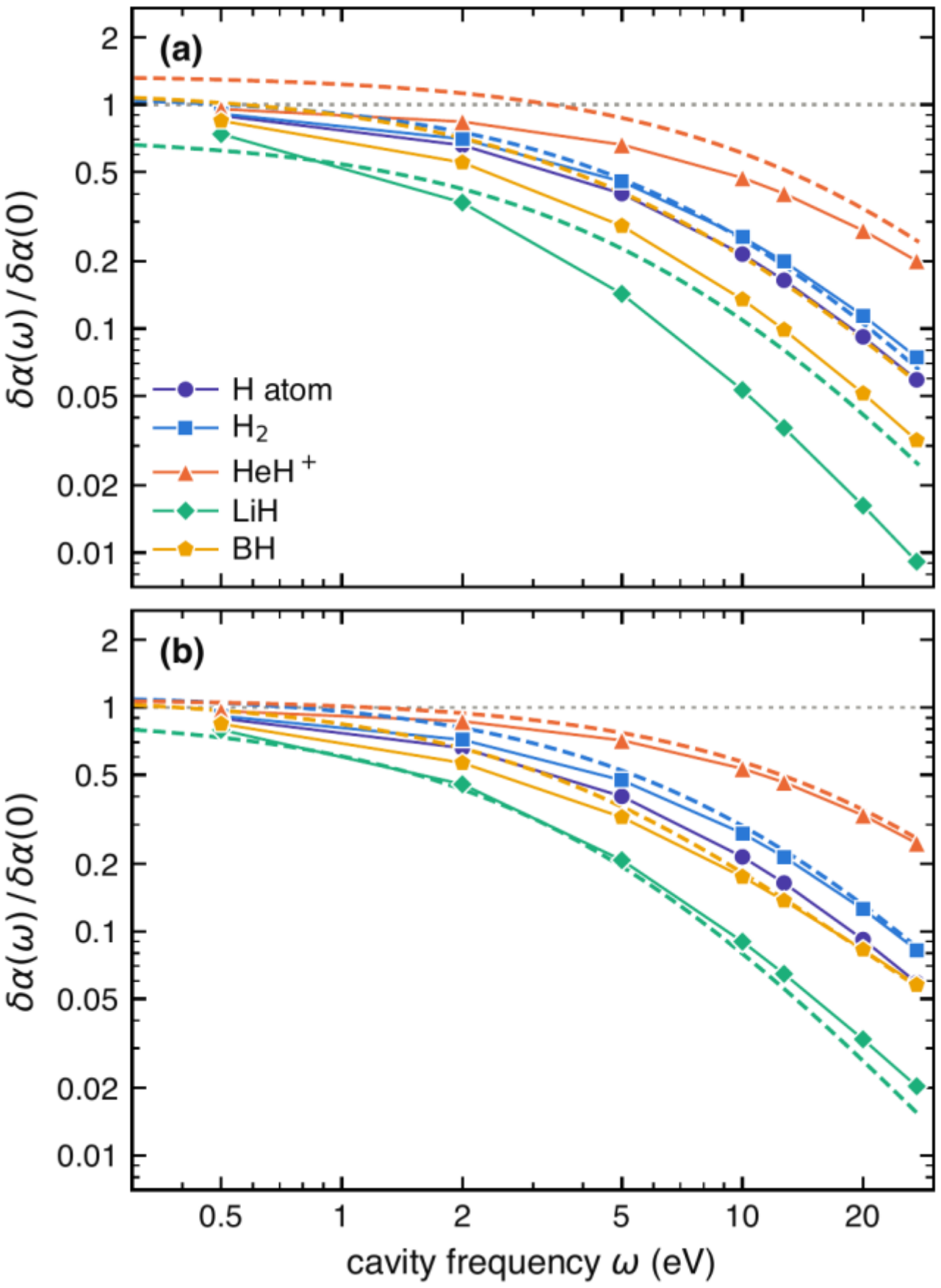

FIG. 1. Ratio $\xi(\omega)$ of the exact second-order change of the static polarizability to its zero-frequency limit, with the cavity polarization and the static field (a) along the bond and (b) perpendicular to it, in the basis sets of Table I. The hydrogen atom has no bond and has the same values in both panels. Dashed lines show SC-QED-HF, whose values perpendicular to the bonds of LiH and BH depend by up to 9% on the choice of orbitals within degenerate eigenspaces of the dipole operator (Sec. S4).

We first consider the hydrogen atom, where Hartree–Fock is exact. The first factor of Eq. (10) is then 1, the QED-HF change equals the exact zero-frequency limit (Table I), and the mean-field error is the missing frequency dependence alone. Figure 1 shows the ratio $\xi(\omega)$ for the atom together with the molecules of Sec. IV B. The magnitude of the exact change of the atom decreases steeply with the cavity frequency, and QED-HF overestimates it by a factor of 1.5 already at 2 eV, far below the first excitation energy of the atom at 10.2 eV. The initial decrease is governed by the energy $E_\gamma$ defined below Eq. (7). With the analytic values of $\delta\alpha(0)$ and $\gamma_0$, $E_\gamma = 8.63$ eV when the field points along the cavity polarization, which is also smaller than the first excitation energy.

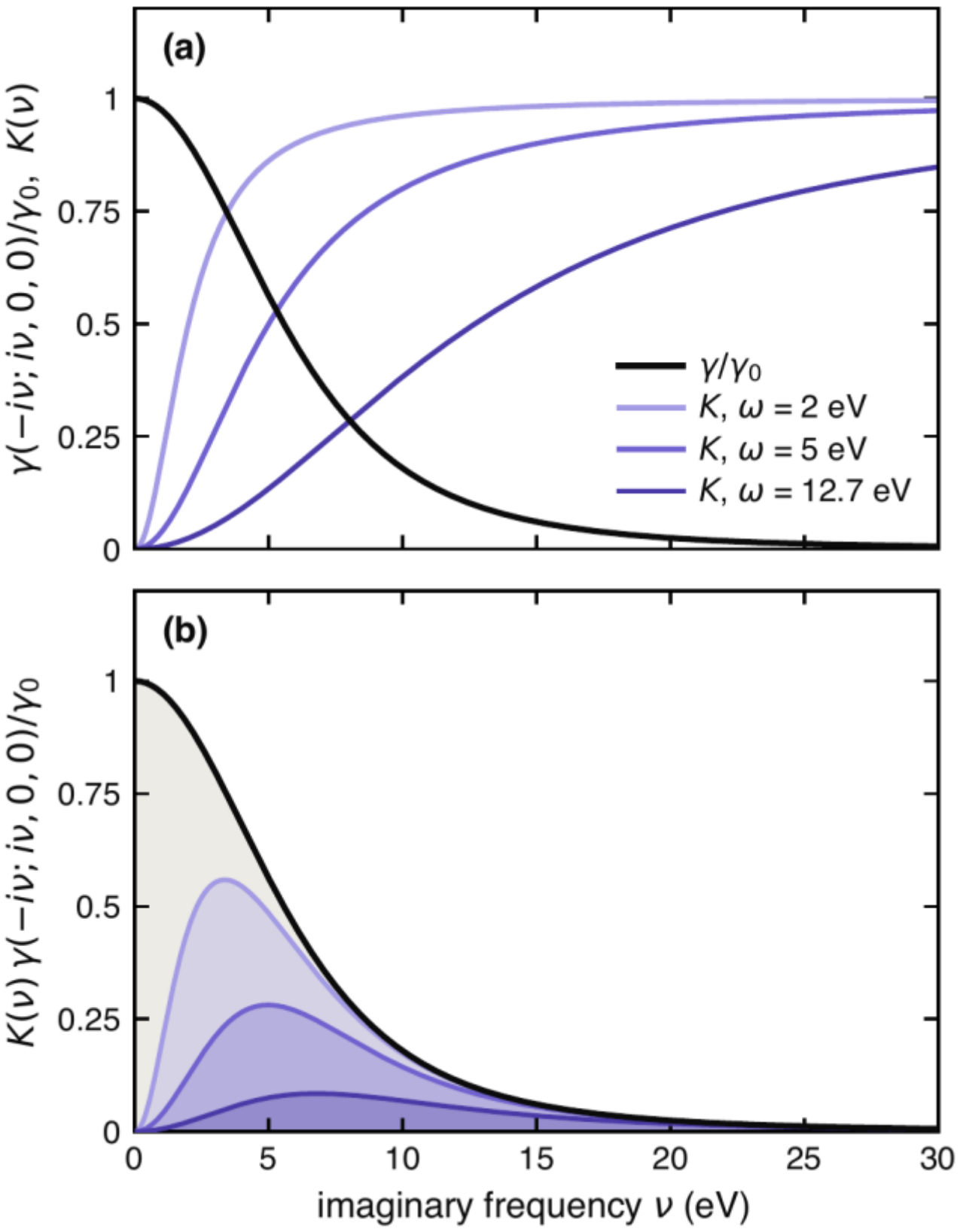

FIG. 2. (a) Second hyperpolarizability of the hydrogen atom at imaginary frequency, relative to its static value, and the kernel $K(\nu)$ for three cavity frequencies. (b) The products $K(\nu)\gamma/\gamma_0$ of the curves in (a), which are proportional to the integrand of Eq. (6). The area under each product relative to the gray area under $\gamma/\gamma_0$ is $\xi(\omega)$.

Figure 2 shows the origin of this decrease. The hyperpolarizability of the atom decays within a few electronvolts of imaginary frequency, and the kernel removes the part of the integrand below $\nu \approx \omega$. A cavity frequency of 2 eV therefore removes about a third of the integral, although it is far from any resonance of the atom. The energy scale of the frequency dependence is thus the range of imaginary frequencies over which the hyperpolarizability decays, which lies well below the first excitation energy.

## B. Exact Results

For multi-electron molecules, both factors of Eq. (10) contribute. The magnitude of the exact change of $H_2$, $HeH^+$, LiH, and BH also decreases with the cavity frequency, both along the bond and perpendicular to it (Fig. 1). The ratio of the QED-HF change to the exact change therefore grows with the cavity frequency for the atom and for the four molecules in both orientations, and in these nine cases it is larger than 1 from 2 eV on (Table I).

TABLE I. Ratio of the QED-HF change to the exact second-order change for the systems of Fig. 1. The last column is the first factor of Eq. (10).

| | | $\omega$ (eV) | | | | | | | |
|---|---|---|---|---|---|---|---|---|---|
| system | basis | 0.5 | 2 | 5 | 10 | 12.7 | 20 | 27.2 | $\omega \to 0$ |
| H | exact | 1.12 | 1.52 | 2.50 | 4.65 | 6.08 | 10.9 | 16.9 | 1.00 |
| $H_2 \parallel$ | aVQZ | 1.22 | 1.58 | 2.46 | 4.34 | 5.59 | 9.74 | 15.0 | 1.11 |
| $H_2 \perp$ | d-aVQZ | 1.26 | 1.61 | 2.43 | 4.20 | 5.35 | 9.17 | 13.9 | 1.15 |
| $HeH^+ \parallel$ | aVTZ | 1.42 | 1.62 | 2.05 | 2.88 | 3.38 | 4.95 | 6.76 | 1.36 |
| $HeH^+ \perp$ | aVTZ | 1.13 | 1.26 | 1.53 | 2.05 | 2.36 | 3.31 | 4.40 | 1.09 |
| LiH $\parallel$ | aVTZ | 0.98 | 1.98 | 5.08 | 13.6 | 20.1 | 44.8 | 79.6 | 0.73 |
| LiH $\perp$ | aVTZ | 1.14 | 1.99 | 4.35 | 10.1 | 14.0 | 27.4 | 44.5 | 0.90 |
| BH $\parallel$ | aVDZ | 1.38 | 2.12 | 4.07 | 8.67 | 11.8 | 22.8 | 36.9 | 1.17 |
| BH $\perp$ | aVDZ | 1.33 | 1.99 | 3.47 | 6.41 | 8.19 | 13.6 | 19.4 | 1.12 |

At small cavity frequencies, this ratio is set by the first factor of Eq. (10), which is given in the last column of Table I. For $H_2$, $HeH^+$, and BH, the QED-HF change is larger in magnitude than the exact zero-frequency limit. The two factors then act in the same direction, and QED-HF overestimates the change at every cavity frequency. For LiH, the QED-HF change is smaller in magnitude than the exact zero-frequency limit, and the two factors oppose each other. Along the bond, they nearly cancel at 0.5 eV, where QED-HF is within 2% of the exact change. This agreement does not persist, because at 2 eV the second factor dominates, and QED-HF overestimates the exact change by a factor of 2.

Two of the nine cases depend on the basis set in ways that do not alter these conclusions. Perpendicular to the bond, the change of $H_2$ requires doubly augmented basis sets and is not converged with respect to the basis set. However, from d-aug-cc-pVTZ to d-aug-cc-pVQZ, $\xi(\omega)$ changes by less than 1% at cavity frequencies up to 12.7 eV, so the frequency dependence of Fig. 1 is better converged than the change itself (Table S2). For BH perpendicular to the bond, the finite basis gives the hyperpolarizability a slowly decaying tail, which may make the change too large in magnitude at high cavity frequencies (Sec. S3). In that case, QED-HF overestimates the change at these frequencies by more than Fig. 1 indicates.

The second-order change of SC-QED-HF is shown as dashed lines in Fig. 1. For the hydrogen atom, it equals the exact change (Sec. S4). For the molecules, it is closer to the exact change than QED-HF at 2, 5, and 12.7 eV in both orientations, and at these frequencies it differs from the exact change by up to a factor of 2.2, for LiH along the bond at 12.7 eV. Because its zero-frequency limit is the QED-HF change, SC-QED-HF carries the first factor of Eq. (10) unchanged, and for LiH it underestimates the change at 0.5 eV. Thus, the orbital-specific coherent states recover a part of the frequency dependence, whereas the electron-correlation error of the first factor remains.

## C. QED-CCSD

FCI calculations are limited to a few electrons, so the comparison for larger molecules requires a correlated method that reproduces the exact second-order change. We use QED-CCSD-21 for this purpose. Intermediate states with two photons enter the energy only at fourth order in $\lambda$. The two-photon amplitudes of QED-CCSD-22 therefore do not contribute to the second-order change, and QED-CCSD-21 and -22 give the same result (Sec. S5). Thus, the only approximation of QED-CCSD-21 at this order is the truncation of the electronic excitations. Table II compares the QED-CCSD-21 change with the exact one for LiH and BH, the two molecules of Sec. IV B with more than two electrons. QED-CCSD-21 is within 2% of the exact change at 2 and 5 eV, and its largest error, for BH along the bond at 12.7 eV, is 6.1%. These errors are small compared with the mean-field errors of Fig. 1.

TABLE II. Second-order change $\delta\alpha/\lambda^2$ (a.u.) of the static polarizability of LiH (aug-cc-pVTZ) and BH (aug-cc-pVDZ) from QED-HF, exact, and from QED-CCSD-21, with the cavity polarization and the field along the bond ($\parallel$) and perpendicular to it ($\perp$). The QED-HF change does not depend on the cavity frequency $\omega$ (eV).

| | | | $\omega = 2$ | | $\omega = 5$ | | $\omega = 12.7$ | |
|---|---|---|---|---|---|---|---|---|
| | | QED-HF | exact | -21 | exact | -21 | exact | -21 |
| LiH | $\parallel$ | −1191 | −600.2 | −596.8 | −234.7 | −233.0 | −59.14 | −57.5 |
| | $\perp$ | −948.2 | −475.7 | −475.2 | −218.0 | −217.6 | −67.75 | −67.3 |
| BH | $\parallel$ | −522.8 | −246.6 | −246.6 | −128.5 | −130.6 | −44.15 | −46.8 |
| | $\perp$ | −196.4 | −98.86 | −99.9 | −56.58 | −56.7 | −23.98 | −22.9 |

At finite coupling strength, terms of higher order in $\lambda$ contribute, and with them higher photon excitations. For LiH at $\lambda = 0.05$ a.u., QED-CCSD-22 is within 4.6% of the exact Pauli–Fierz change, whereas at $\lambda = 0.1$ a.u., three-photon amplitudes are needed at high cavity frequencies (Sec. S5). The overestimate by QED-HF and the accuracy of QED-CCSD-22 at $\lambda = 0.05$ a.u. also hold for a cavity polarization tilted from the bond, for which the change of the polarizability has off-diagonal elements (Sec. S5). The photon truncation that a calculation requires thus depends on the coupling strength, whereas the comparisons of Sec. IV D are made at second order, where QED-CCSD-21 suffices.

## D. Polyatomic molecules

To compare QED-HF with correlated results beyond the molecules of Sec. IV B, we computed the second-order change of $H_2O$, $CH_4$, formaldehyde, ethylene, *s-trans*-1,3-butadiene, and *p*-nitroaniline with QED-HF and QED-CCSD-21. Extrapolating the QED-CCSD-21 change to $\omega = 0$ gives the correlated zero-frequency limit, so the two factors of Eq. (10) can be shown separately, with QED-CCSD-21 in place of the exact change. For BH, this extrapolation reproduces the exact zero-frequency limit to within 1.2% (Sec. S6). Figures 3 and 4 show the two factors and their product.

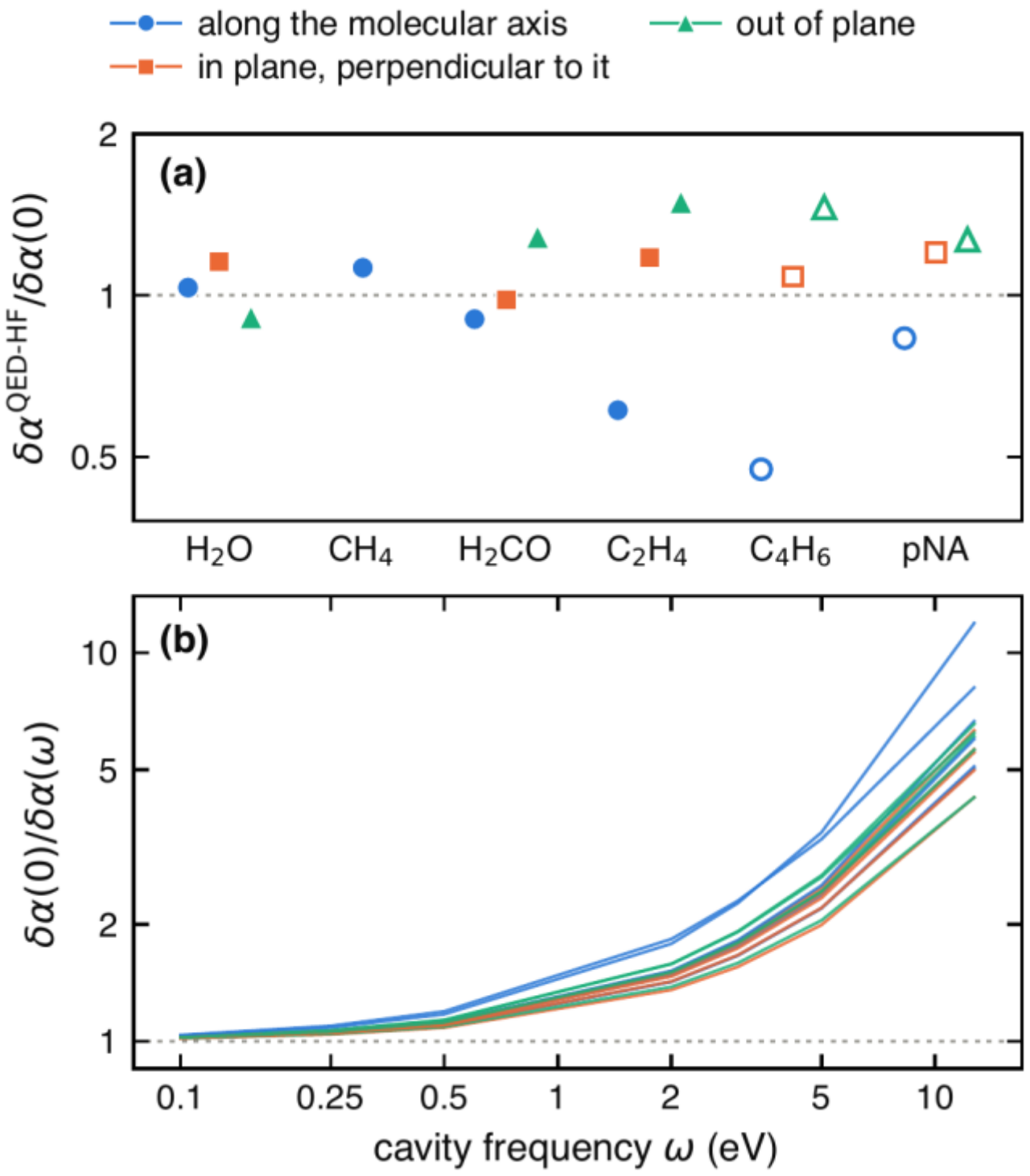

FIG. 3. The two factors of Eq. (10) for the molecules of Sec. IV D (aug-cc-pVTZ, filled symbols, or aug-cc-pVDZ, open symbols), with QED-CCSD-21 in place of the exact change. (a) First factor, the ratio of the QED-HF change to the zero-frequency limit of the QED-CCSD-21 change. (b) Second factor, the ratio of the zero-frequency limit to the QED-CCSD-21 change at the cavity frequency $\omega$. The cavity polarization and the static field point along the in-plane molecular axis, the in-plane perpendicular axis, or the out-of-plane axis (for $CH_4$, the $S_4$ axis; for butadiene, $C_4H_6$, the axes L, S, and N of Sec. S6).

The first factor depends strongly on the molecule and on the axis [Fig. 3(a)]. It lies between 0.47 and 1.49, on both sides of 1. Its smallest values occur along the C=C bond of ethylene and along the long axis of butadiene, where the QED-HF change is 0.61 and 0.47 of the correlated zero-frequency limit, respectively, and its largest values occur perpendicular to the molecular plane of the same two molecules. For these $\pi$ systems, QED-HF thus underestimates the field dependence of the dipole variance along the carbon chain and overestimates it perpendicular to the molecular plane.

In contrast, the second factor is similar for all molecules and axes [Fig. 3(b)]. The magnitude of the correlated change decreases with the cavity frequency in every case, and at 2 eV the change amounts to roughly two thirds of its zero-frequency limit. In the infrared, the decrease is nearly linear in the cavity frequency, as expected from Eq. (7). At 0.1 eV, the change is within 4% of its zero-frequency limit for every component, and at 0.5 eV it is up to 16% smaller (Table S10). Thus, at 0.1 eV, the ratio of the QED-HF to the correlated change is close to the first factor.

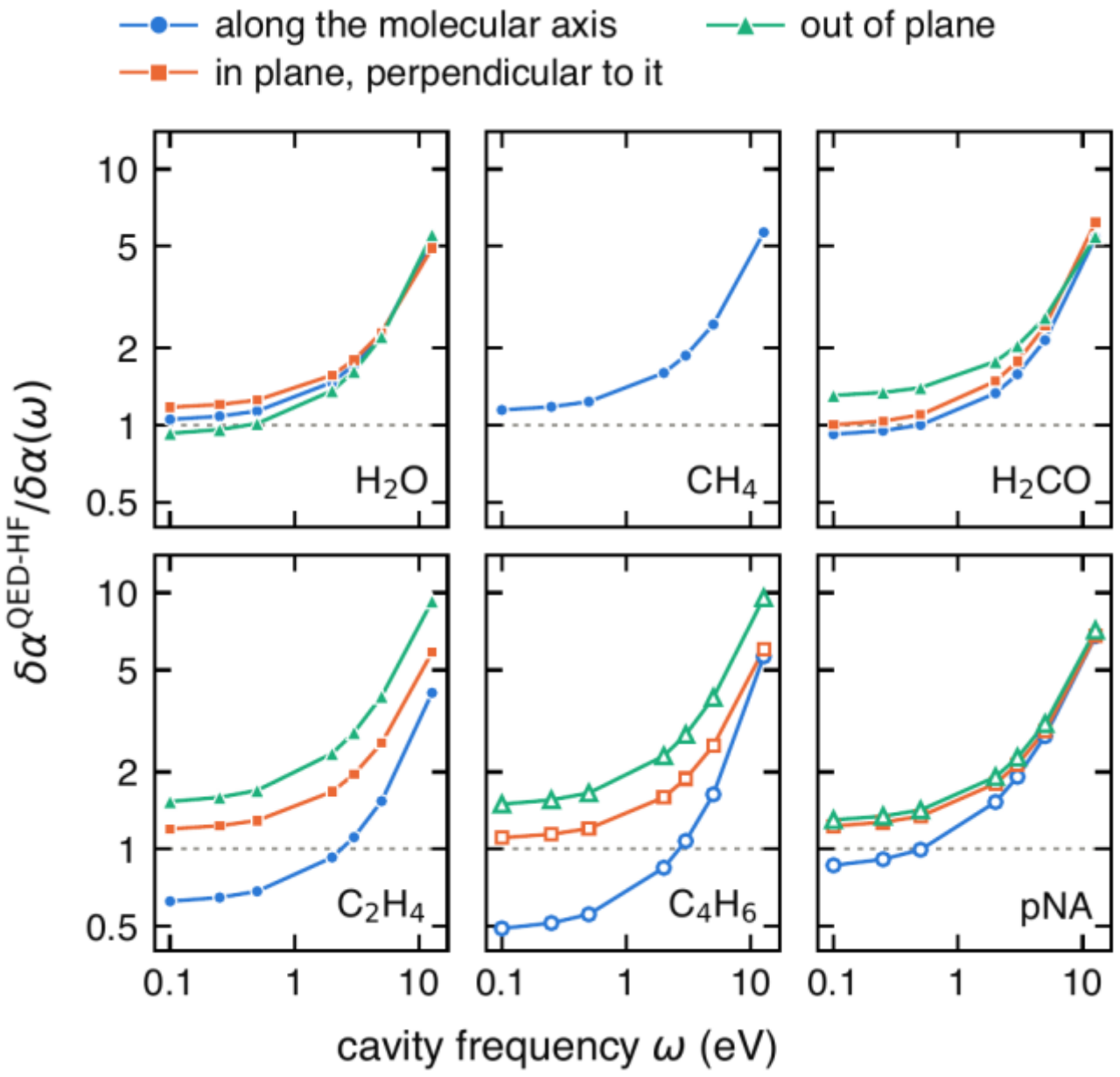

FIG. 4. Product of the two factors of Fig. 3, the ratio of the QED-HF to the QED-CCSD-21 change, for each molecule. Symbols and labels as in Fig. 3.

The product of the two factors is the ratio of the QED-HF to the QED-CCSD-21 change (Fig. 4). At 2 and 3 eV, in the visible range, this ratio lies between 0.8 and 2.9. Along the C=C bond of ethylene and the long axis of butadiene, the small first factor outweighs the second factor at low cavity frequencies, as for LiH along the bond, and QED-HF underestimates the change in the infrared and, for butadiene, also at 2 eV. From 5 eV on, the second factor dominates, and QED-HF overestimates every component by a factor that grows with the cavity frequency. These deviations are far larger than the largest error of QED-CCSD-21 in Table II.

For *p*-nitroaniline, the first factor is 0.83 along the $C_2$ axis, which passes through the amino and nitro groups, and above 1 along the two perpendicular axes [Fig. 3(a)]. Along the $C_2$ axis, the correlated change decreases faster in the infrared than for any other component, and QED-HF underestimates the change at 0.1 eV and overestimates it from 2 eV on (Fig. 4). At the settings of DePrince and Yuwono,[16] our QED-HF calculations reproduce the polarizabilities of *p*-nitroaniline that they reported (Sec. S6).

The magnitudes of these ratios are not converged with respect to the basis set. From aug-cc-pVDZ to aug-cc-pVTZ, the ratio changes by up to 30% for the four smaller molecules, and the d-aug-cc-pVTZ basis set changes the ratio of $H_2O$ along its $C_2$ axis by a further 7% at most and that of ethylene along the C=C bond by a further 13% at most (Sec. S6). However, the qualitative findings hold for all basis sets. The ratio grows with the cavity frequency, and along the C=C bond of ethylene it is below 1 at low cavity frequencies.

## V. Discussion and Conclusions

We have shown that the cavity-induced change of the static polarizability in mean-field QED is the zero-frequency limit of the exact change at any coupling strength, evaluated with a mean-field wave function. At second order and at a finite cavity frequency, the ratio of the mean-field to the exact change is therefore a product of two factors, the electron-correlation error in the field dependence of the dipole variance, which can have either sign and the frequency dependence that a coherent state of the cavity mode cannot describe for a static property. The second factor grew with the cavity frequency for every system studied here, and according to Eq. (11), in the exact ground state it requires at any coupling strength that a static field change the squeezing of the vacuum field.

These results demonstrate how mean-field cavity polarizabilities should be interpreted. A QED-HF or mean-field QEDFT change is an estimate of the zero-frequency limit, and it applies to a cavity only if $2\omega$ is small compared with the energy $E_\gamma$ that governs the initial decrease of the change [Eq. (7)]. For the polyatomic molecules studied here, the correlated change at 0.1 eV is within 4% of its zero-frequency limit. At higher infrared frequencies the decrease grows, and it is larger for molecules with a smaller $E_\gamma$, such as LiH (Table S3). Where the condition holds, the mean-field error is close to the first factor, which involves no photonic degrees of freedom and can be removed by evaluating Eq. (8) with a correlated dipole variance of the isolated molecule. At the visible and ultraviolet frequencies of electronic strong coupling, the second factor is as important as the first, and in the visible range the QED-HF change was between 0.8 and 2.9 times the QED-CCSD-21 change. Therefore, agreement between a mean-field and a correlated change at a single cavity frequency can result from a cancellation of the two factors, as for LiH along the bond.

Beyond the zero-frequency limit, the change requires the frequency dependence that a coherent state does not include. Methods that correlate the electrons with the photon mode include this dependence, and at second order in $\lambda$, QED-CCSD-21 reproduced the exact change of LiH and BH to within about 6%. Alternatively, Eq. (6) gives the change from the second hyperpolarizability of the isolated molecule at imaginary frequencies, without a photonic wave function, and the accuracy of this hyperpolarizability then determines both the zero-frequency limit and the frequency dependence. At finite coupling strength, the photon truncation of QED-CC theory has to increase with $\lambda$ (Sec. IV C). Because the ratios discussed here do not depend on the coupling strength at second order, the conclusions about the methods hold at any weak coupling. The changes themselves are small for a single molecule. At $\lambda = 0.05$ a.u. and 2 eV, the correlated second-order changes of the polyatomic molecules amount to between 0.7 and 2.8% of the polarizability of the isolated molecule.

The analysis is not specific to the polarizability or to a single cavity mode. Equation (5) holds for any static perturbation of the electronic Hamiltonian, so the cavity-induced change of other static properties is an integral with the same kernel. For instance, the change of the dipole moment involves the first hyperpolarizability of the isolated molecule, and mean-field QED again gives its zero-frequency limit. The same holds for reaction and activation energies, whose dependence on the cavity frequency is given by the difference in squeezing between the two structures.[49] For several cavity modes, the second-order change is a sum over the modes, each with its own kernel. Moreover, Eq. (6) provides a test for density functionals of electron–photon correlation, because a functional evaluated self-consistently in a static field implies a second hyperpolarizability, and its zero-frequency limit and initial slope can be compared with Eqs. (8) and (7).

Our results are restricted to a single molecule with fixed nuclei, coupled to a single cavity mode in the dipole approximation. At infrared cavity frequencies, the nuclear response, which is absent here, also contributes to the polarizability, and the collective coupling of many molecules[24,25] is outside the scope of this work. For the polyatomic molecules, the magnitudes of the ratios are not converged with respect to the basis set, although the ratios grow with the cavity frequency in every basis set that was tested. Analytic QED-CC response functions would extend the correlated results to larger molecules and basis sets.

## Supplementary Material

See the supplementary material for geometries, basis sets, and numerical settings, the exact second-order changes, the change at small and large cavity frequencies, the second-order SC-QED-HF change, the results at finite coupling strength and for a tilted cavity polarization, the data for the polyatomic molecules, and the derivations of the fixed-displacement polarizability and of the zero-frequency limit. Refs. 67–73 are cited only in the supplementary material.

## Acknowledgments

This work was supported by the Air Force Office of Scientific Research under Grant No. FA9550-24-1-0199. We acknowledge the use of generative artificial intelligence tools (Anthropic’s Claude Opus and Fable) in preparing scripts for data generation and analysis as well as in editing and revising the text. The authors assume all responsibility for the correctness of the results.

## Author Declarations

### Conflict of Interest

The author has no conflicts to disclose.

### Author Contributions

Kurt R. Brorsen: Conceptualization (lead), Software (lead), Writing (lead)

## Data Availability

The data that support the findings of this study are available within the article and its supplementary material. The codes and the data underlying the figures and tables are openly available in Zenodo at https://doi.org/10.5281/zenodo.24753845.

# Supplementary Material: Cavity-Frequency Dependence of Static Molecular Polarizabilities beyond Mean-Field QED

Kurt R. Brorsen, Department of Chemistry, University of Missouri, Columbia, Missouri 65211, United States (brorsenk@missouri.edu)

Equation, table, and figure numbers without the prefix S, and all reference numbers, refer to the main text. In the tables, $\delta\alpha/\lambda^2$ is the second-order change of the static polarizability and $\Delta\alpha$ the change at finite $\lambda$, both in a.u., and cavity frequencies $\omega$ are in eV. Unless noted, the DSE is in the $d \cdot d$ form, and the cavity polarization and the static field point along the same axis, which for the diatomic molecules is the bond ($\parallel$) or perpendicular to it ($\perp$). aVXZ and d-aVXZ denote aug-cc-pVXZ and d-aug-cc-pVXZ, and an empty cell or a dash marks a value that was not computed.

## S1. Computational details

Section S8 gives the Cartesian coordinates. The aug-cc-pVXZ basis sets of H, He, B, C, and O are those of PySCF,[59,60] and the d-aug-cc-pVXZ sets and the Li sets are from the Basis Set Exchange library.[55] The Li aug-cc-pVDZ and aug-cc-pVTZ sets are version 1 of that library,[54] and the Li aug-cc-pCVTZ set is the earlier EMSL set.[67,68] For LiH, d-aug-cc-pVTZ denotes the H d-aug-cc-pVTZ set and the Li aug-cc-pVTZ set with one even-tempered diffuse shell added per angular momentum (exponent $\alpha_1^2/\alpha_2$ from the two smallest exponents $\alpha_1 < \alpha_2$). Spherical basis functions were used, and all electrons were correlated.

Field derivatives were taken with five-point stencils and Richardson extrapolation, at steps of 1, 2, and $4 \times 10^{-3}$ a.u. for the second-order changes and the QED-HF values of Eq. (9), and at steps of 2 and $4 \times 10^{-3}$ a.u. for the QED-HF and QED-CCSD polarizabilities at finite $\lambda$. The changes at finite $\lambda$ are differences from the Hartree–Fock or CCSD polarizability of the isolated molecule. The QED-CC equations were converged to residual norms below $10^{-10}$, the QED-HF orbital gradient to below $3 \times 10^{-10}$ a.u., and the change of $\lambda\langle\hat{D}\rangle$ between iterations to below $10^{-11}$ a.u.

In the Q form of the DSE, the operator

$$\hat{C}_1 = \sum_{pq} \left[ \langle p | (\hat{\boldsymbol{\lambda}} \cdot \mathbf{r})^2 | q \rangle - \sum_{r} (\hat{\boldsymbol{\lambda}} \cdot \mathbf{r})_{pr} (\hat{\boldsymbol{\lambda}} \cdot \mathbf{r})_{rq} \right] \hat{a}_p^\dagger \hat{a}_q \tag{S1}$$

is added to $\hat{D}^2$, where $p$, $q$, and $r$ label orthonormal spin orbitals. It adds the frequency-independent term $-(\lambda^2/2)\, \partial^2 \langle \hat{C}_1 \rangle_{\mathbf{F}} / \partial F_i\, \partial F_j$ to $\delta\alpha_{ij}$. For $H_2$ perpendicular to the bond, this term is $-7.4\lambda^2$ a.u. in aug-cc-pVDZ and $-0.09\lambda^2$ a.u. in d-aug-cc-pVQZ, and Table S3 gives it for LiH. Table S10 gives the first factor of the polyatomic molecules in the Q form. For $HeH^+$, the change does not depend on the origin, because a shift of the origin changes $\hat{D}$ by a constant, which the displacement of the photon mode absorbs.

## S2. Exact second-order results

Tables S1–S4 give the exact second-order changes. For the hydrogen atom, Eq. (4) was evaluated in a basis of 60 Laguerre functions (exponent 1) for each $l \leq 7$ and differentiated with a five-point stencil at a step of $10^{-3}$ a.u., which converges the values to a relative $10^{-6}$. For LiH and BH, the sum in Eq. (4) was evaluated as $E^{(2)}(\mathbf{F})/\lambda^2 = \frac{1}{2}[\mathbf{v} \cdot \mathbf{v} - \omega\, \mathbf{v} \cdot (\hat{H}_e - \mathbf{F} \cdot \hat{\mathbf{d}} - E_0^{(0)}(\mathbf{F}) + \omega)^{-1}\mathbf{v}]$ with $\mathbf{v} = \hat{Q}\hat{D}|0\rangle$, where $\hat{Q}$ projects onto the complement of the FCI ground state $|0\rangle$, by preconditioned conjugate gradients.

At $R = 1.449\, a_0$, the d-aug-cc-pVQZ changes of $H_2$ agree to within 1.3% with those obtained from the explicitly correlated $\gamma(-i\nu; i\nu, 0,0)$ of Bishop and Pipin.[69] For $HeH^+$, d-aug-cc-pVTZ changes the aug-cc-pVTZ values by at most 5.6%.

Equation (6) was checked against exact Pauli–Fierz polarizabilities of $H_2$ and $HeH^+$ (aug-cc-pVDZ), extrapolated to $\lambda \rightarrow 0$, in four orientations, including a tilted cavity polarization, at seven cavity frequencies, and in both forms of the DSE. The largest relative difference is $8.3 \times 10^{-7}$.

## S3. Small and large cavity frequencies

For a cavity frequency below all excitation energies of the molecule, expanding Eq. (4) in $\omega$ gives

$$E^{(2)}(\mathbf{F}) = \frac{\lambda^2}{2} \langle \delta\hat{D}^2 \rangle_{\mathbf{F}} - \frac{\lambda^2}{4}\, \alpha_{\lambda\lambda}(0; \mathbf{F})\, \omega + O(\omega^2), \tag{S2}$$

and its second field derivative is Eq. (7), because that of $\alpha_{\lambda\lambda}(0; \mathbf{F})$ is $\gamma_{\lambda\lambda ij}(0; 0,0,0)$. The linear term is the decrease of the photon zero-point energy that results when the static polarizability lowers the cavity frequency.[25,40,46,70–72]

In a finite basis, the Thomas–Reiche–Kuhn sum $S_{\mathrm{TRK}} = 2 \sum_{k>0} |D_{k0}|^2 \Delta E_k$ depends on the static field, and at cavity frequencies above all excitation energies of the basis

$$\begin{aligned} \delta\alpha &\rightarrow -\frac{\lambda^2 t}{4\omega}, \\ t &= \frac{\partial^2 S_{\mathrm{TRK}}}{\partial F_i\, \partial F_j}, \end{aligned} \tag{S3}$$

where $t$ vanishes in a complete basis. For BH perpendicular to the bond, $t = 23.9$ a.u. (Table S4). For $H_2$ perpendicular to the bond in aug-cc-pVDZ, $t = -8.3$ a.u., and the change is positive at 27.2 eV (Table S2).

## S4. Strong coupling QED-HF at second order in $\lambda$

Expanding the SC-QED-HF energy [Eq. (11) of the Supplementary Information of Ref. 12] to second order in $\lambda$ gives

$$E_{\mathrm{SC}}^{(2)}(\mathbf{F}) = \frac{\lambda^2}{2} \min_{\eta} \left[ \langle (\hat{D} - \hat{Z})^2 \rangle + \frac{\Gamma[\hat{Z}]}{\omega} \right], \tag{S4}$$

$$\hat{Z} = \sum_p \eta_p \hat{E}_{pp},$$

where $p$ labels the orbitals that diagonalize $\hat{D}$ in the basis, $\eta_p$ are the orbital-specific coherent-state parameters, $\Gamma[\hat{Z}] = -\frac{1}{2}\langle[\hat{Z}, [\hat{Z}, \hat{H}_e - \mathbf{F} \cdot \hat{\mathbf{d}}]]\rangle$, and the expectation values are taken with the Hartree–Fock determinant in the field. The bracket is quadratic in the $\eta_p$, and its minimum was obtained from linear equations (Table S5). For $\omega \rightarrow 0$, the minimum is the Hartree–Fock dipole variance, which gives Eq. (9), and for one electron it is $2E^{(2)}/\lambda^2$ of Eq. (4).

When an eigenvalue of $\hat{D}$ is degenerate, the change depends on the choice of orbitals within the degenerate set, as perpendicular to the bonds of LiH and BH. We treat eigenvalues within $10^{-8}$ a.u. as degenerate and, as the $e^T$ program does,[73] take within each degenerate set the orbitals that diagonalize the RHF Fock matrix without the field plus $10^{-3}(\hat{d}_x + \hat{d}_y + \hat{d}_z)$. The resulting changes are larger in magnitude than those of the orbitals that minimize the bracket in each field, by up to 2.3% for LiH and 9% for BH. For $H_2$ (6-31G**) and LiH (6-31G), the minimized bracket agrees to within a relative $2 \times 10^{-7}$ with SC-QED-HF energies from $e^T$ at small $\lambda$.

## S5. Finite coupling strength

Figure S1 and Tables S6 and S7 compare QED-HF and QED-CCSD-21, -22, and -23 with the exact change at finite $\lambda$, and Fig. S2 and Table S8 do so for a cavity polarization tilted from the bond. The exact polarizability was obtained from the linear-response (Sternheimer) equation[58] for the Pauli–Fierz FCI ground state. The photon space was truncated at 8 to 16 photons, depending on $\lambda$ and $\omega$, and four additional photons change $\Delta\alpha$ by less than $10^{-8}$ a.u. For LiH along the bond at 2 eV, the exact change is 0.91 of its second-order value at $\lambda = 0.05$ a.u. and 0.72 at $\lambda = 0.1$ a.u. To second order in $\lambda$, the QED-CCSD-21 and -22 changes of LiH and $H_2$ agree to within 0.1%. Independent implementations with explicit excitation operators in the product space of determinants and photon-number states reproduce the QED-CCSD-23 correlation energies to $3 \times 10^{-13}$ $E_h$.

For LiH (bond along $x$) with $\hat{\boldsymbol{\lambda}} = (1,1,1)/\sqrt{3}$, the off-diagonal elements of the QED-HF and QED-CCSD tensors were obtained from field derivatives along $(\hat{\mathbf{x}} + \hat{\mathbf{y}})/\sqrt{2}$, $(\hat{\mathbf{x}} + \hat{\mathbf{z}})/\sqrt{2}$, and $(\hat{\mathbf{y}} + \hat{\mathbf{z}})/\sqrt{2}$.

## S6. Polyatomic molecules

Tables S9 and S10 give the results for the molecules of Sec. IV D. For butadiene, L is the in-plane principal axis of the largest static RHF polarizability, $(0.9840, -0.1784, 0)$ in the frame of Sec. S8, S is the in-plane axis perpendicular to L, and N is the normal to the molecular plane. The second-order coefficients were extrapolated from $\lambda = 0.025$ and 0.0125 a.u., and including $\lambda = 0.05$ a.u. changes them by at most 0.4%. At $\lambda = 0.0125$ a.u. and for the isolated molecule, the convergence thresholds were tightened to $10^{-12}$, except for the orbital gradient.

The zero-frequency limit of the QED-CCSD-21 change is the value at $\omega = 0$ of the quadratic polynomial through the changes at 0.1, 0.25, and 0.5 eV. For BH (aug-cc-pVDZ), the limits obtained in this way are within 1.2% of the exact limits of Table S4. For LiH (aug-cc-pVTZ), the same polynomial through the exact changes at these frequencies is within 0.12% of the exact limits of Table S3.

For *p*-nitroaniline, the two-electron integrals of QED-CCSD-21 were density fitted with the aug-cc-pVDZ-RI auxiliary basis set. For formaldehyde, density fitting changes the QED-CCSD-21 change by at most 0.05%. For *p*-nitroaniline at the settings of DePrince and Yuwono[16] (their geometry, aug-cc-pVDZ, density-fitted Coulomb and exchange integrals, Q form of the DSE, $\lambda = 0.05$ a.u., cavity polarized along $z$), our QED-HF reproduces their isotropic polarizabilities of 93.423 a.u. without the cavity and 91.588 a.u. in the cavity.

## S7. Fixed photon displacement and Eqs. (11) and (12)

With $\hat{X} = (\hat{b}^\dagger + \hat{b})/\sqrt{2}$ and $\hat{P} = i(\hat{b}^\dagger - \hat{b})/\sqrt{2}$, the Hamiltonian of Eq. (1) in a static field is

$$\hat{H}_e - \mathbf{F} \cdot \hat{\mathbf{d}} + \frac{\omega}{2}\hat{P}^2 + \frac{1}{2}(\sqrt{\omega}\,\hat{X} - \lambda\hat{D})^2 - \frac{\omega}{2}. \tag{S5}$$

A source term $-j\hat{X}$ added to Eq. (S5) acts on the molecule as an additional static field $\boldsymbol{\lambda}j/\sqrt{\omega}$. With $j$ chosen such that a field along $\hat{\boldsymbol{\lambda}}$ does not change $\langle\hat{X}\rangle$, the induced dipole moment gives the polarizability at fixed photon displacement,

$$\alpha_{\lambda\lambda}^{\text{fix}} = \frac{\alpha_{\lambda\lambda}}{1 + \lambda^2\alpha_{\lambda\lambda}} = \alpha_{\lambda\lambda} - \lambda^2\alpha_{0,\lambda\lambda}^2 + O(\lambda^4), \tag{S6}$$

where $\alpha_{\lambda\lambda}$ is the polarizability of Sec. II A. In the cavity Born–Oppenheimer approximation at the photon coordinate of the field-free ground state, the electronic Hamiltonian $\hat{H}_e - \mathbf{F} \cdot \hat{\mathbf{d}} + (\lambda^2/2)(\hat{D} - \langle\hat{D}\rangle_0)^2$ does not contain $\omega$, and its polarizability along $\hat{\boldsymbol{\lambda}}$ is $\alpha_{0,\lambda\lambda} + \delta\alpha(0) - \lambda^2\alpha_{0,\lambda\lambda}^2$ to second order, which is $\alpha_{\lambda\lambda}^{\text{fix}}$ for $\omega \to 0$.

The relation $(\partial E_0/\partial\omega)_{\boldsymbol{\lambda}} = \langle\delta\hat{P}^2\rangle - 1/2$ is derived in Ref. 49. The static field and $\hat{C}_1$ act only on the electrons, so the relation holds at every $\mathbf{F}$ and in both forms of the DSE. It also holds for an approximate state whose energy obeys the Hellmann–Feynman theorem with respect to $\omega$ and is stationary with respect to a squeezing of the photon mode,[49] as in QED-HF. The SC-QED-HF state is obtained from the product of a Slater determinant and the photon vacuum by a transformation that commutes with $\hat{P}$,[12] so it has $\langle\delta\hat{P}^2\rangle = 1/2$ in every field. Its energy is not stationary with respect to a squeezing of the photon mode and depends on $\omega$, so SC-QED-HF does not satisfy Eq. (11).

For $\omega \to 0$ at fixed $\boldsymbol{\lambda}$, the ground-state energy approaches $E_{\text{CBO}}$, the minimum of $\langle\hat{H}_e - \mathbf{F} \cdot \hat{\mathbf{d}}\rangle + (\lambda^2/2)\langle\delta\hat{D}^2\rangle$ over all electronic states, because

$$E_{\text{CBO}} - \frac{\omega}{2} \leq E_0 \leq E_{\text{CBO}}. \tag{S7}$$

The upper bound is the energy of the product of the minimizing electronic state and a coherent state. The lower bound follows from Eq. (S5), because $\hat{P}^2$ is not negative and, at every value $x$ of $\sqrt{\omega}\hat{X}$, the lowest eigenvalue of $\hat{H}_e - \mathbf{F} \cdot \hat{\mathbf{d}} + (x - \lambda\hat{D})^2/2$ is at least $E_{\text{CBO}}$. When a single electronic state attains the minimum $E_{\text{CBO}}$, the ground-state energy differs from it to leading order by the change of the zero-point energy of the photon mode, which is linear in the cavity frequency as in Eq. (S2) and smooth in the field, and the field derivatives of the ground-state energy therefore approach those of $E_{\mathrm{CBO}}$. For $HeH^+$ (aug-cc-pVDZ, $\omega = 2$ eV), the two sides of Eq. (12), with $\alpha_{ij}(0) = -\partial^2 E_{\mathrm{CBO}}/\partial F_i\,\partial F_j$, agree to within $10^{-7}$ of their value at $\lambda = 0.05$ and 0.3 a.u.

In Table S11, the second-order squeezing is $s = -\partial E^{(2)}/\partial\omega = (\lambda^2/2)\sum_k |D_{k0}|^2 \Delta E_k/(\Delta E_k + \omega)^2$ from Eq. (4). At $\lambda = 0.05$ a.u., $s$ was evaluated from the exact Pauli–Fierz ground state, and $\partial\alpha/\partial\omega$ by finite differences of the exact $\alpha$ in $\omega$.

TABLE S1. Exact $\delta\alpha/\lambda^2$ of the hydrogen atom and its ratio $\xi$ to the zero-frequency limit, with the static field along the cavity polarization ($\hat{\mathbf{f}} \parallel \hat{\boldsymbol{\lambda}}$) or perpendicular to it ($\hat{\mathbf{f}} \perp \hat{\boldsymbol{\lambda}}$).

| | $\hat{\mathbf{f}} \parallel \hat{\boldsymbol{\lambda}}$ | | $\hat{\mathbf{f}} \perp \hat{\boldsymbol{\lambda}}$ | |
| --- | --- | --- | --- | --- |
| $\omega$ | $\delta\alpha/\lambda^2$ | $\xi$ | $\delta\alpha/\lambda^2$ | $\xi$ |
| 0.5 | −47.24 | 0.893 | −17.98 | 0.905 |
| 2 | −34.84 | 0.659 | −13.71 | 0.690 |
| 5 | −21.19 | 0.401 | −8.78 | 0.442 |
| 10 | −11.37 | 0.215 | −4.99 | 0.251 |
| 12.7 | −8.69 | 0.164 | −3.91 | 0.197 |
| 20 | −4.86 | 0.092 | −2.29 | 0.115 |
| 27.2 | −3.12 | 0.059 | −1.51 | 0.076 |
| $\omega \to 0$ | −423/8 | 1 | −159/8 | 1 |

TABLE S2. Exact $\delta\alpha/\lambda^2$ of $H_2$ and $HeH^+$, with the zero-frequency limit and the QED-HF value.

| | | $\omega$ (eV) | | | | | | | | |
| --- | --- | --- | --- | --- | --- | --- | --- | --- | --- | --- |
| system | basis | 0.5 | 2 | 5 | 10 | 12.7 | 20 | 27.2 | $\omega \to 0$ | QED-HF |
| $H_2 \parallel$ | aVDZ | −29.01 | −22.65 | −14.92 | −8.66 | −6.81 | −4.00 | −2.64 | −31.73 | −35.35 |
| | aVTZ | −28.91 | −22.35 | −14.45 | −8.18 | −6.36 | −3.64 | −2.37 | −31.73 | −35.19 |
| | aVQZ | −29.50 | −22.77 | −14.70 | −8.31 | −6.46 | −3.71 | −2.41 | −32.40 | −36.09 |
| | d-aVTZ | −30.43 | −23.47 | −15.13 | −8.55 | −6.64 | −3.81 | −2.48 | −33.43 | −37.03 |
| | d-aVQZ | −30.01 | −23.14 | −14.91 | −8.41 | −6.53 | −3.74 | −2.43 | −32.98 | −36.68 |
| $H_2 \perp$ | aVDZ | −4.73 | −3.51 | −2.02 | −0.83 | −0.49 | −0.02 | 0.18 | −5.25 | −7.46 |
| | aVTZ | −19.47 | −15.57 | −10.64 | −6.44 | −5.15 | −3.14 | −2.14 | −21.10 | −24.70 |
| | aVQZ | −23.44 | −18.59 | −12.51 | −7.43 | −5.89 | −3.53 | −2.37 | −25.49 | −29.42 |
| | d-aVTZ | −25.65 | −20.09 | −13.28 | −7.72 | −6.07 | −3.57 | −2.36 | −28.03 | −32.48 |
| | d-aVQZ | −26.88 | −21.05 | −13.89 | −8.05 | −6.31 | −3.69 | −2.42 | −29.36 | −33.81 |
| $HeH^+ \parallel$ | aVDZ | −1.069 | −0.937 | −0.737 | −0.523 | −0.444 | −0.304 | −0.223 | −1.119 | −1.537 |
| | aVTZ | −1.148 | −1.009 | −0.796 | −0.566 | −0.482 | −0.329 | −0.241 | −1.201 | −1.630 |
| $HeH^+ \perp$ | aVDZ | −0.383 | −0.334 | −0.257 | −0.170 | −0.138 | −0.079 | −0.045 | −0.401 | −0.456 |
| | aVTZ | −0.824 | −0.741 | −0.609 | −0.455 | −0.395 | −0.282 | −0.212 | −0.854 | −0.932 |

TABLE S3. Exact $\delta\alpha/\lambda^2$ of LiH, with the zero-frequency limit and the QED-HF value. Li aCVTZ denotes aug-cc-pCVTZ on Li and aug-cc-pVTZ on H. Lower panel: $C_1$ term of the Q form, static $\gamma_0$, $E_\gamma$ (eV), and the FCI polarizability $\alpha_0$ of the isolated molecule.

| | basis | 0.5 | 2 | 5 | 10 | 12.7 | 20 | 27.2 | $\omega \to 0$ | QED-HF |
| --- | --- | --- | --- | --- | --- | --- | --- | --- | --- | --- |
| $\parallel$ | aVTZ | −1213.7 | −600.2 | −234.7 | −87.4 | −59.1 | −26.6 | −15.0 | −1641.9 | −1191.2 |
| $\parallel$ | Li aCVTZ | −1215.0 | −600.4 | −234.2 | −86.6 | −58.4 | −26.0 | −14.4 | −1643.9 | −1181.5 |
| $\parallel$ | d-aVTZ | −1242.5 | −616.4 | −240.5 | −88.2 | −59.1 | −25.6 | −13.8 | −1677.5 | −1226.8 |
| $\parallel$ | aVDZ | −1405.8 | −698.8 | −280.4 | −110.6 | −77.5 | −38.3 | −23.6 | −1903.2 | −1261.4 |
| $\perp$ | aVTZ | −832.6 | −475.7 | −218.0 | −94.3 | −67.7 | −34.6 | −21.3 | −1048.5 | −948.2 |
| $\perp$ | Li aCVTZ | −830.1 | −473.5 | −216.4 | −93.4 | −67.1 | −34.2 | −21.1 | −1046.0 | −950.8 |
| $\perp$ | d-aVTZ | −847.1 | −481.8 | −219.3 | −93.9 | −67.2 | −33.8 | −20.7 | −1068.8 | −964.9 |
| $\perp$ | aVDZ | −725.3 | −403.2 | −176.4 | −71.0 | −49.2 | −22.8 | −12.9 | −923.2 | −795.8 |

| | $C_1$ term | | | $\gamma_0$ | | $E_\gamma$ | | $\alpha_0$ |
| --- | --- | --- | --- | --- | --- | --- | --- | --- |
| | aVTZ | aCVTZ | d-aVTZ | aVTZ | d-aVTZ | aVTZ | d-aVTZ | aVTZ |
| $\parallel$ | −14.1 | −15.6 | −1.5 | $1.165 \times 10^5$ | $1.181 \times 10^5$ | 3.07 | 3.09 | 26.01 |
| $\perp$ | −10.6 | −10.4 | −0.3 | $5.597 \times 10^4$ | $5.749 \times 10^4$ | 4.08 | 4.05 | 29.95 |

TABLE S4. Exact $\delta\alpha/\lambda^2$ of BH (aVDZ), with the zero-frequency limit and the QED-HF value. Lower panel: TRK sum $S_{\mathrm{TRK}}$, its second field derivative $t$ [Eq. (S3)], static $\gamma_0$, $E_\gamma$ (eV), and the FCI polarizability $\alpha_0$ of the isolated molecule.

| | 0.5 | 2 | 5 | 10 | 12.7 | 20 | 27.2 | $\omega \to 0$ | QED-HF |
| --- | --- | --- | --- | --- | --- | --- | --- | --- | --- |
| $\parallel$ | −378.5 | −246.6 | −128.5 | −60.31 | −44.15 | −22.95 | −14.17 | −446.9 | −522.8 |
| $\perp$ | −147.7 | −98.86 | −56.58 | −30.66 | −23.98 | −14.49 | −10.10 | −175.0 | −196.4 |

| | $S_{\mathrm{TRK}}$ | $t$ | $\gamma_0$ | $E_\gamma$ | $\alpha_0$ |
| --- | --- | --- | --- | --- | --- |
| $\parallel$ | 4.51 | 6.3 | $1.682 \times 10^4$ | 5.78 | 23.44 |
| $\perp$ | 4.15 | 23.9 | $6.953 \times 10^3$ | 5.48 | 20.39 |

TABLE S5. $\delta\alpha/\lambda^2$ from SC-QED-HF and exact. For $\omega \rightarrow 0$, the SC-QED-HF entry is the QED-HF value.

| | | | $\omega$ (eV) | | | | | |
|---|---|---|---|---|---|---|---|---|
| system | basis | | 0.5 | 2 | 5 | 12.7 | 27.2 | $\omega \rightarrow 0$ |
| $H_2 \parallel$ | aVQZ | exact | −29.50 | −22.77 | −14.70 | −6.459 | −2.412 | −32.40 |
| | | SC-QED-HF | −32.50 | −24.39 | −15.07 | −6.181 | −2.166 | −36.09 |
| $H_2 \perp$ | d-aVQZ | exact | −26.88 | −21.05 | −13.89 | −6.314 | −2.425 | −29.36 |
| | | SC-QED-HF | −30.78 | −23.77 | −15.35 | −6.738 | −2.499 | −33.81 |
| $HeH^+ \parallel$ | aVTZ | exact | −1.148 | −1.009 | −0.7961 | −0.4816 | −0.2411 | −1.201 |
| | | SC-QED-HF | −1.553 | −1.351 | −1.049 | −0.6153 | −0.2971 | −1.630 |
| $HeH^+ \perp$ | aVTZ | exact | −0.8236 | −0.7410 | −0.6089 | −0.3954 | −0.2116 | −0.8542 |
| | | SC-QED-HF | −0.8973 | −0.8048 | −0.6575 | −0.4220 | −0.2225 | −0.9317 |
| LiH $\parallel$ | aVTZ | exact | −1213.7 | −600.2 | −234.7 | −59.14 | −14.96 | −1641.9 |
| | | SC-QED-HF | −1024.4 | −690.6 | −373.8 | −131.5 | −41.30 | −1191.2 |
| LiH $\perp$ | aVTZ | exact | −832.6 | −475.7 | −218.0 | −67.75 | −21.33 | −1048.5 |
| | | SC-QED-HF | −769.3 | −451.2 | −204.1 | −58.11 | −16.26 | −948.2 |
| BH $\parallel$ | aVDZ | exact | −378.5 | −246.6 | −128.5 | −44.15 | −14.17 | −446.9 |
| | | SC-QED-HF | −455.1 | −316.9 | −181.3 | −71.18 | −25.81 | −522.8 |
| BH $\perp$ | aVDZ | exact | −147.7 | −98.86 | −56.58 | −23.98 | −10.10 | −175.0 |
| | | SC-QED-HF | −169.4 | −114.8 | −63.06 | −24.41 | −9.963 | −196.4 |

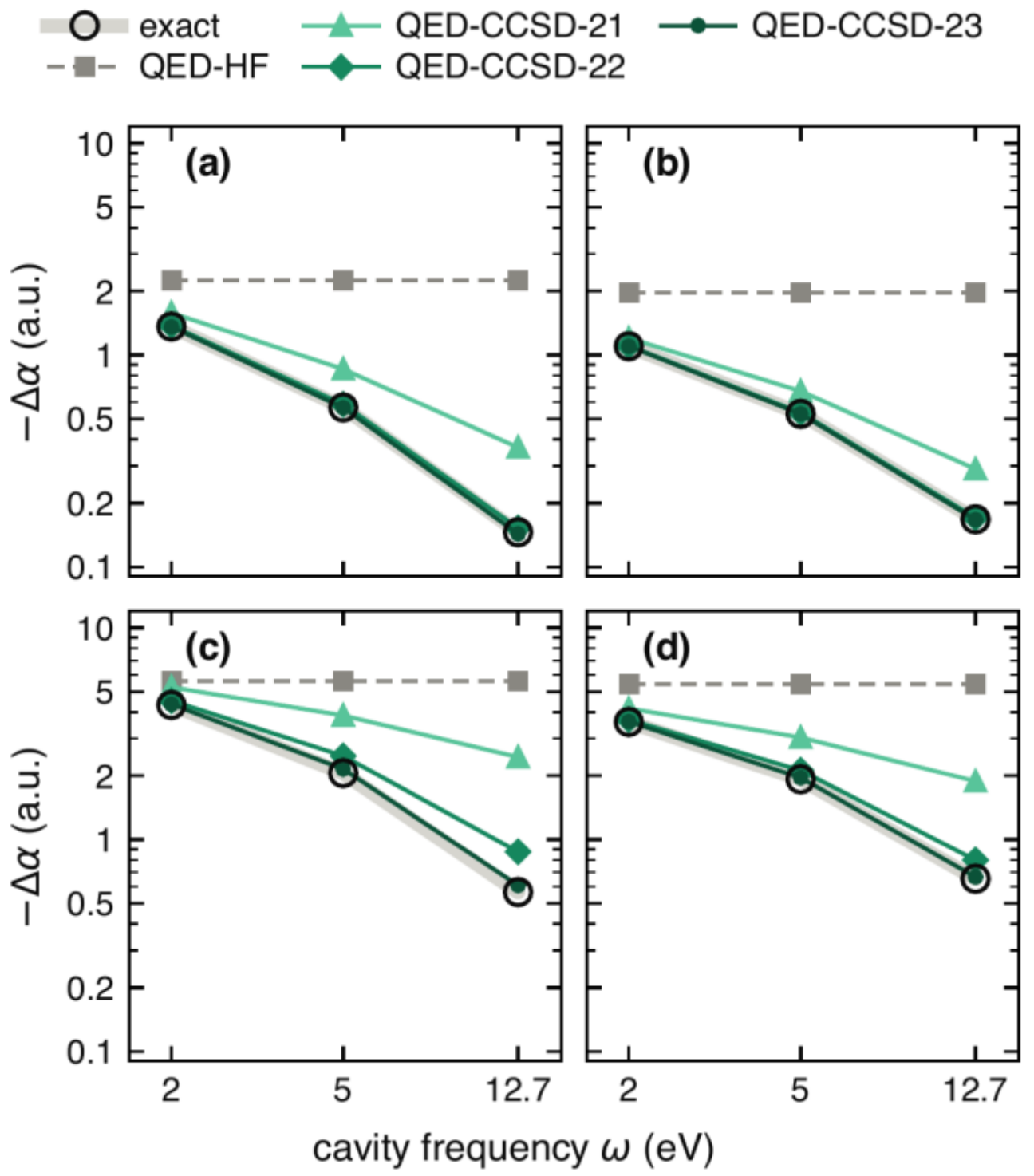

FIG. S1. $-\Delta\alpha$ of LiH (aVTZ) along the bond [(a) and (c)] and perpendicular to it [(b) and (d)], at $\lambda = 0.05$ a.u. [(a) and (b)] and 0.1 a.u. [(c) and (d)].

TABLE S6. $\Delta\alpha$ at $\lambda = 0.05$ a.u. for BH and $H_2O$ (aVDZ) and LiH (aVTZ), with $q = (\Delta\alpha_{23} - \Delta\alpha_{22})/|\Delta\alpha_{23}|$ and $\epsilon_X = \Delta\alpha_X/\Delta\alpha_{\text{exact}} - 1$. The axes of $H_2O$ are those of Table S9.

| | | $\omega$ | QED-HF | $\Delta\alpha_{21}$ | $\Delta\alpha_{22}$ | $\Delta\alpha_{23}$ | $q$ (%) | exact | $\epsilon_{22}$ (%) | $\epsilon_{23}$ (%) |
|---|---|---|---|---|---|---|---|---|---|---|
| BH | $\parallel$ | 2 | −1.12 | −0.601 | −0.576 | −0.574 | 0.21 | −0.575 | 0.18 | −0.023 |
| | | 5 | −1.12 | −0.362 | −0.318 | −0.316 | 0.62 | −0.312 | 2.0 | 1.4 |
| | | 12.7 | −1.12 | −0.159 | −0.117 | −0.115 | 0.96 | −0.109 | 6.4 | 5.4 |
| | $\perp$ | 2 | −0.453 | −0.249 | −0.242 | −0.242 | 0.050 | −0.238 | 1.4 | 1.4 |
| | | 5 | −0.453 | −0.150 | −0.140 | −0.140 | 0.11 | −0.139 | 0.64 | 0.53 |
| | | 12.7 | −0.453 | −0.0662 | −0.0574 | −0.0573 | 0.12 | −0.0594 | −3.5 | −3.6 |
| $H_2O$ | $z$ | 2 | −0.0989 | −0.0671 | −0.0665 | −0.0665 | $< 0.05$ | — | — | — |
| | | 5 | −0.0989 | −0.0430 | −0.0419 | −0.0419 | $< 0.08$ | — | — | — |
| | | 12.7 | −0.0989 | −0.0178 | −0.0164 | −0.0164 | $< 0.2$ | — | — | — |
| | $y$ | 2 | −0.0822 | −0.0496 | −0.0493 | −0.0493 | $< 0.07$ | — | — | — |
| | | 5 | −0.0822 | −0.0342 | −0.0335 | −0.0335 | $< 0.09$ | — | — | — |
| | | 12.7 | −0.0822 | −0.0162 | −0.0153 | −0.0153 | $< 0.2$ | — | — | — |
| | $x$ | 2 | −0.111 | −0.0834 | −0.0826 | −0.0826 | $< 0.04$ | — | — | — |
| | | 5 | −0.111 | −0.0509 | −0.0493 | −0.0493 | $< 0.07$ | — | — | — |
| | | 12.7 | −0.111 | −0.0192 | −0.0175 | −0.0175 | $< 0.2$ | — | — | — |
| LiH | $\parallel$ | 2 | −2.26 | −1.58 | −1.38 | −1.36 | 1.5 | −1.36 | 1.1 | −0.37 |
| | | 5 | −2.26 | −0.858 | −0.586 | −0.564 | 3.8 | −0.566 | 3.5 | −0.31 |
| | | 12.7 | −2.26 | −0.366 | −0.153 | −0.143 | 6.6 | −0.146 | 4.6 | −1.9 |
| | $\perp$ | 2 | −1.98 | −1.20 | −1.11 | −1.10 | 0.52 | −1.10 | 0.46 | −0.058 |
| | | 5 | −1.98 | −0.676 | −0.535 | −0.527 | 1.4 | −0.528 | 1.3 | −0.078 |
| | | 12.7 | −1.98 | −0.290 | −0.170 | −0.167 | 2.0 | −0.168 | 1.6 | −0.48 |

TABLE S7. As Table S6, at $\lambda = 0.1$ a.u.

| | | $\omega$ | QED-HF | $\Delta\alpha_{21}$ | $\Delta\alpha_{22}$ | $\Delta\alpha_{23}$ | $q$ (%) | exact | $\epsilon_{22}$ (%) | $\epsilon_{23}$ (%) |
|---|---|---|---|---|---|---|---|---|---|---|
| BH | $\parallel$ | 2 | −3.24 | −2.09 | −1.95 | −1.93 | 0.85 | −1.93 | 1.1 | 0.21 |
| | | 5 | −3.24 | −1.52 | −1.21 | −1.17 | 3.8 | −1.15 | 5.8 | 1.9 |
| | | 12.7 | −3.24 | −0.890 | −0.493 | −0.450 | 9.5 | −0.427 | 15 | 5.4 |
| | $\perp$ | 2 | −1.48 | −0.947 | −0.885 | −0.882 | 0.41 | −0.862 | 2.6 | 2.2 |
| | | 5 | −1.48 | −0.647 | −0.540 | −0.534 | 1.2 | −0.526 | 2.8 | 1.6 |
| | | 12.7 | −1.48 | −0.342 | −0.231 | −0.227 | 1.7 | −0.232 | −0.48 | −2.1 |
| $H_2O$ | $z$ | 2 | −0.362 | −0.256 | −0.249 | −0.249 | 0.070 | — | — | — |
| | | 5 | −0.362 | −0.176 | −0.161 | −0.161 | 0.26 | — | — | — |
| | | 12.7 | −0.362 | −0.0836 | −0.0651 | −0.0647 | 0.62 | — | — | — |
| | $y$ | 2 | −0.305 | −0.189 | −0.185 | −0.185 | 0.043 | — | — | — |
| | | 5 | −0.305 | −0.137 | −0.129 | −0.129 | 0.18 | — | — | — |
| | | 12.7 | −0.305 | −0.0722 | −0.0604 | −0.0601 | 0.50 | — | — | — |
| | $x$ | 2 | −0.402 | −0.321 | −0.310 | −0.310 | 0.10 | — | — | — |
| | | 5 | −0.402 | −0.211 | −0.191 | −0.190 | 0.35 | — | — | — |
| | | 12.7 | −0.402 | −0.0943 | −0.0697 | −0.0691 | 0.77 | — | — | — |
| LiH | $\parallel$ | 2 | −5.58 | −5.24 | −4.52 | −4.36 | 3.8 | −4.32 | 4.7 | 0.81 |
| | | 5 | −5.58 | −3.85 | −2.48 | −2.15 | 15 | −2.06 | 21 | 4.6 |
| | | 12.7 | −5.58 | −2.45 | −0.875 | −0.608 | 44 | −0.565 | 55 | 7.6 |
| | $\perp$ | 2 | −5.44 | −4.16 | −3.68 | −3.61 | 2.0 | −3.59 | 2.4 | 0.41 |
| | | 5 | −5.44 | −3.03 | −2.12 | −1.96 | 8.3 | −1.93 | 10 | 1.7 |
| | | 12.7 | −5.44 | −1.89 | −0.800 | −0.666 | 20 | −0.654 | 22 | 1.9 |

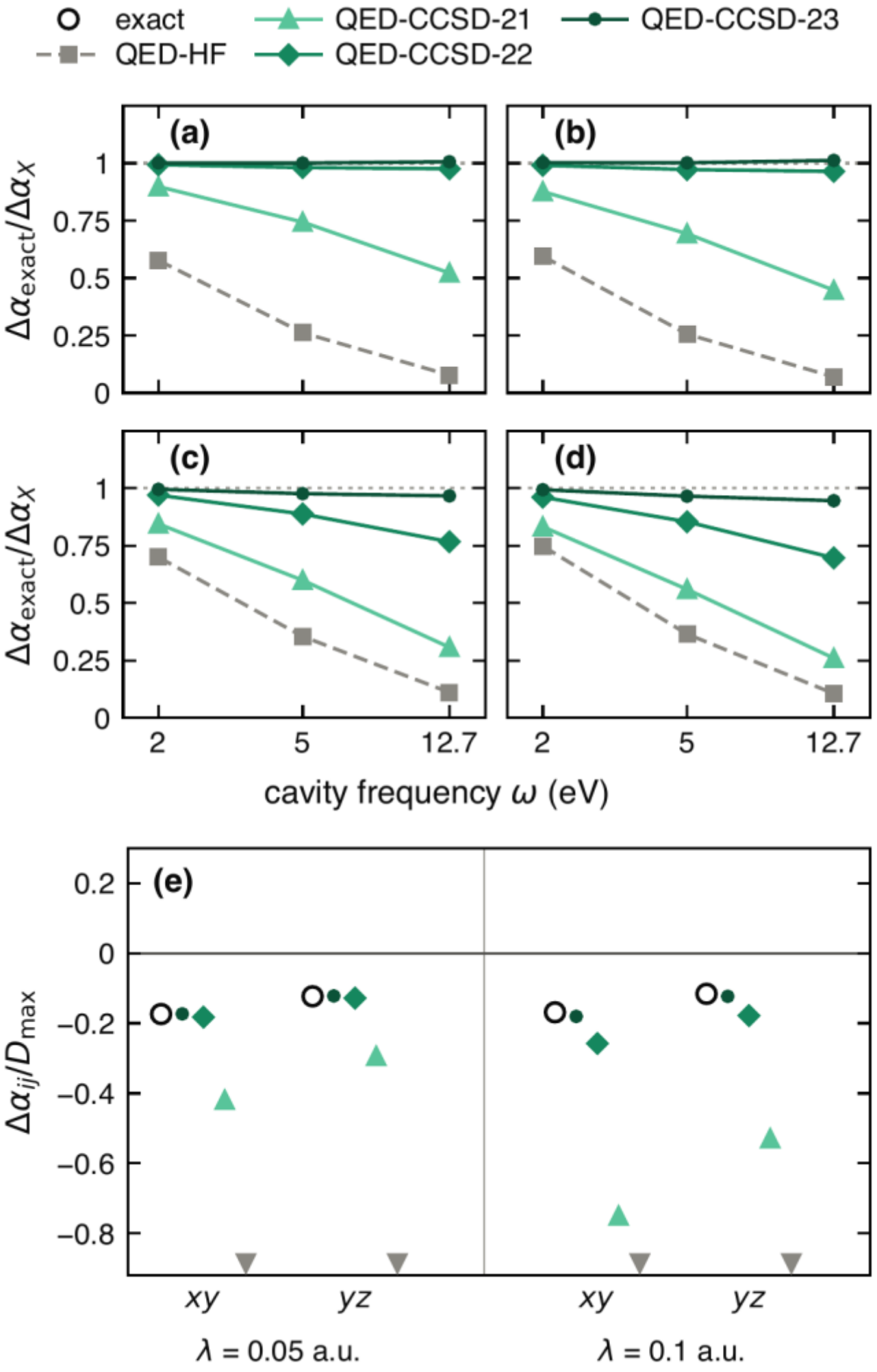

FIG. S2. LiH (aVTZ) with the cavity polarization tilted from the bond. (a)–(d) Ratio $\Delta\alpha_{\text{exact}}/\Delta\alpha_X$ at $\lambda = 0.05$ a.u. [(a) and (b)] and 0.1 a.u. [(c) and (d)], with the change projected on $\hat{\boldsymbol{\lambda}} = (1,1,1)/\sqrt{3}$, at $54.7^\circ$ to the bond [(a) and (c)], and on $\hat{\boldsymbol{\lambda}} = (\sqrt{3}/2,0,1/2)$, at $30^\circ$ to the bond [(b) and (d)]. (e) Off-diagonal elements for $\hat{\boldsymbol{\lambda}} = (1,1,1)/\sqrt{3}$ at 12.7 eV, in units of $D_{\text{max}}$ of Table S8. Arrows mark QED-HF values below the plotted range.

TABLE S8. LiH (aVTZ) with $\hat{\boldsymbol{\lambda}} = (1,1,1)/\sqrt{3}$: largest magnitude $D_{\text{max}}$ among the exact $xx$, $yy$, and $\hat{\boldsymbol{\lambda}} \cdot \Delta\alpha \cdot \hat{\boldsymbol{\lambda}}$, Frobenius norm of the exact $\Delta\alpha$, and relative error (%) of each method in this norm.

| $\lambda$ | $\omega$ | $D_{\text{max}}$ | $\Vert \Delta\alpha_{\text{exact}} \Vert_F$ | QED-HF | -21 | -22 | -23 |
|---|---|---|---|---|---|---|---|
| 0.05 | 2 | 1.3143 | 1.5308 | 64.5 | 10.6 | 0.570 | 0.291 |
| | 5 | 0.5968 | 0.7121 | 251 | 31.5 | 1.68 | 0.296 |
| | 12.7 | 0.1765 | 0.2209 | 1029 | 79.7 | 2.04 | 0.812 |
| 0.1 | 2 | 4.3118 | 5.0743 | 36.9 | 17.3 | 2.83 | 0.429 |
| | 5 | 2.1861 | 2.6303 | 161 | 61.4 | 11.2 | 2.11 |
| | 12.7 | 0.6860 | 0.8688 | 689 | 196 | 25.5 | 2.83 |

TABLE S9. $\delta\alpha/\lambda^2$ from QED-HF and QED-CCSD-21 (aVDZ; lower rows aVTZ and d-aVTZ), with the CCSD polarizability $\alpha_0$ of the isolated molecule.

| | | | | QED-CCSD-21, $\omega$ (eV) | | | | |
| --- | --- | --- | --- | --- | --- | --- | --- | --- |
| molecule | axis | $\alpha_0$ | QED-HF | 0.5 | 2 | 3 | 5 | 12.7 |
| $H_2O$ | $z$ ($C_2$) | 8.83 | −40.8 | −35.8 | −27.2 | −23.0 | −17.0 | −6.6 |
| | $y$ (in plane) | 9.67 | −33.8 | −25.3 | −20.2 | −17.5 | −13.6 | −6.2 |
| | $x$ (out of plane) | 8.43 | −45.8 | −46.2 | −33.8 | −28.0 | −20.0 | −7.0 |
| $CH_4$ | $z$ ($S_4$) | 16.24 | −96.1 | −75.8 | −58.9 | −50.6 | −38.5 | −17.3 |
| $H_2CO$ | $z$ (C=O) | 21.94 | −86.0 | −87.3 | −65.5 | −55.2 | −40.5 | −15.7 |
| | $y$ (in plane) | 16.90 | −96.5 | −88.2 | −64.9 | −54.2 | −39.3 | −15.0 |
| | $x$ (out of plane) | 12.27 | −58.1 | −40.7 | −31.8 | −27.3 | −20.9 | −9.5 |
| $C_2H_4$ | $z$ (C=C) | 33.99 | −82.0 | −153.1 | −113.2 | −94.6 | −68.6 | −26.1 |
| | $y$ (in plane) | 24.13 | −130.2 | −105.0 | −81.4 | −69.9 | −53.2 | −23.8 |
| | $x$ (out of plane) | 21.58 | −318.3 | −189.8 | −134.0 | −109.6 | −77.4 | −30.2 |
| butadiene | L | 79.72 | −420.9 | −756.8 | −498.2 | −391.7 | −257.6 | −74.5 |
| | S | 43.85 | −282.7 | −235.2 | −177.6 | −150.3 | −111.7 | −47.1 |
| | N | 36.10 | −541.3 | −327.3 | −234.6 | −193.6 | −138.9 | −56.7 |
| $p$-nitroaniline | $z$ ($C_2$) | 140.9 | −2403 | −2418 | −1575 | −1256 | −872 | −355 |
| | $x$ (in plane) | 98.73 | −545.1 | −406.1 | −302.8 | −255.0 | −188.7 | −80.3 |
| | $y$ (out of plane) | 54.60 | −522.2 | −368.0 | −273.2 | −229.6 | −169.5 | −73.2 |
| $H_2O$, aVTZ | $z$ ($C_2$) | 9.17 | −52.8 | −46.5 | −35.9 | −30.7 | −23.2 | −10.0 |
| | $y$ (in plane) | 9.74 | −40.6 | −32.3 | −25.9 | −22.6 | −17.6 | −8.3 |
| | $x$ (out of plane) | 8.79 | −59.5 | −58.7 | −43.7 | −36.7 | −26.9 | −10.7 |
| $CH_4$, aVTZ | $z$ ($S_4$) | 16.27 | −112.4 | −90.9 | −70.2 | −60.1 | −45.4 | −19.8 |
| $H_2CO$, aVTZ | $z$ (C=O) | 21.86 | −100.1 | −99.8 | −75.0 | −63.3 | −46.6 | −18.5 |
| | $y$ (in plane) | 17.15 | −117.3 | −106.8 | −79.0 | −66.1 | −48.2 | −19.0 |
| | $x$ (out of plane) | 12.65 | −74.9 | −53.5 | −42.2 | −36.7 | −28.5 | −13.7 |
| $C_2H_4$, aVTZ | $z$ (C=C) | 33.97 | −115.4 | −168.8 | −124.5 | −103.8 | −75.0 | −28.4 |
| | $y$ (in plane) | 24.46 | −158.9 | −123.0 | −94.9 | −81.2 | −61.4 | −27.1 |
| | $x$ (out of plane) | 21.70 | −376.0 | −222.1 | −159.5 | −131.9 | −95.3 | −40.5 |
| $H_2O$, d-aVTZ | $z$ ($C_2$) | 9.37 | −64.1 | −60.2 | −45.9 | −39.0 | −29.0 | −11.8 |
| $C_2H_4$, d-aVTZ | $z$ (C=C) | 33.97 | −131.0 | −180.0 | −131.3 | −108.9 | −78.0 | −28.6 |

TABLE S10. Zero-frequency limit of the QED-CCSD-21 change, the first factor of Eq. (10) with this limit in place of the exact one, and $\xi(\omega)$ at the three infrared frequencies (aVDZ; lower rows aVTZ and d-aVTZ). The last column gives the first factor in the Q form of the DSE.

| | | | | $\xi(\omega)$ | | | first factor |
|---|---|---|---|---|---|---|---|
| molecule | axis | $\delta\alpha(0)/\lambda^2$ | first factor | 0.1 | 0.25 | 0.5 | Q form |
| $H_2O$ | $z$ ($C_2$) | −39.6 | 1.03 | 0.980 | 0.951 | 0.905 | 0.98 |
| | $y$ (in plane) | −27.4 | 1.23 | 0.984 | 0.960 | 0.922 | 1.15 |
| | $x$ (out of plane) | −51.9 | 0.88 | 0.977 | 0.943 | 0.891 | 0.83 |
| $CH_4$ | $z$ ($S_4$) | −83.1 | 1.16 | 0.981 | 0.954 | 0.912 | 1.14 |
| $H_2CO$ | $z$ (C=O) | −96.9 | 0.89 | 0.979 | 0.948 | 0.900 | 0.88 |
| | $y$ (in plane) | −98.9 | 0.98 | 0.977 | 0.944 | 0.892 | 0.95 |
| | $x$ (out of plane) | −44.6 | 1.30 | 0.982 | 0.955 | 0.913 | 1.26 |
| $C_2H_4$ | $z$ (C=C) | −171.1 | 0.48 | 0.978 | 0.945 | 0.895 | 0.55 |
| | $y$ (in plane) | −115.2 | 1.13 | 0.981 | 0.954 | 0.912 | 1.13 |
| | $x$ (out of plane) | −216.6 | 1.47 | 0.973 | 0.935 | 0.877 | 1.44 |
| butadiene | L | −887.9 | 0.47 | 0.968 | 0.922 | 0.852 | 0.50 |
| | S | −260.8 | 1.08 | 0.979 | 0.949 | 0.902 | 1.08 |
| | N | −371.3 | 1.46 | 0.975 | 0.938 | 0.882 | 1.43 |
| $p$-nitroaniline | $z$ ($C_2$) | −2888 | 0.83 | 0.964 | 0.913 | 0.837 | 0.83 |
| | $x$ (in plane) | −453.4 | 1.20 | 0.978 | 0.946 | 0.896 | 1.19 |
| | $y$ (out of plane) | −411.4 | 1.27 | 0.977 | 0.945 | 0.894 | 1.25 |
| $H_2O$, aVTZ | $z$ ($C_2$) | −51.1 | 1.03 | 0.981 | 0.953 | 0.910 | 1.01 |
| | $y$ (in plane) | −35.1 | 1.16 | 0.984 | 0.960 | 0.923 | 1.13 |
| | $x$ (out of plane) | −65.4 | 0.91 | 0.978 | 0.946 | 0.896 | 0.88 |
| $CH_4$, aVTZ | $z$ ($S_4$) | −99.8 | 1.13 | 0.981 | 0.954 | 0.910 | 1.12 |
| $H_2CO$, aVTZ | $z$ (C=O) | −110.8 | 0.90 | 0.979 | 0.948 | 0.901 | 0.90 |
| | $y$ (in plane) | −119.6 | 0.98 | 0.977 | 0.945 | 0.894 | 0.98 |
| | $x$ (out of plane) | −58.3 | 1.29 | 0.983 | 0.957 | 0.917 | 1.27 |
| $C_2H_4$, aVTZ | $z$ (C=C) | −188.9 | 0.61 | 0.977 | 0.945 | 0.894 | 0.63 |
| | $y$ (in plane) | −135.3 | 1.17 | 0.981 | 0.953 | 0.910 | 1.18 |
| | $x$ (out of plane) | −252.0 | 1.49 | 0.974 | 0.938 | 0.881 | 1.48 |
| $H_2O$, d-aVTZ | $z$ ($C_2$) | −66.4 | 0.97 | 0.980 | 0.951 | 0.906 | 0.96 |
| $C_2H_4$, d-aVTZ | $z$ (C=C) | −202.2 | 0.65 | 0.977 | 0.943 | 0.890 | 0.65 |

TABLE S11. Squeezing $s = 1/2 - \langle \delta \hat{P}^2 \rangle$ without the static field and its second field derivative $s''$ (a.u. per eV). Upper panel: second-order coefficients for the hydrogen atom, LiH (aVTZ), and BH (aVDZ). Lower panel: exact values for LiH at $\lambda = 0.05$ a.u., with $\partial\alpha / \partial\omega$ and its relative difference from $s''$.

| | | $\omega$ (eV) | | | | |
|---|---|---|---|---|---|---|
| | | 0.5 | 2 | 5 | 12.7 | 27.2 |
| H atom | $s/\lambda^2$ | 1.033 | 0.8161 | 0.5495 | 0.2613 | 0.1060 |
| | $s''/\lambda^2$, $\hat{\mathbf{f}} \parallel \hat{\boldsymbol{\lambda}}$ | 10.35 | 6.562 | 3.106 | 0.8074 | 0.1712 |
| | $s''/\lambda^2$, $\hat{\mathbf{f}} \perp \hat{\boldsymbol{\lambda}}$ | 3.501 | 2.306 | 1.159 | 0.3326 | 0.07758 |
| LiH $\parallel$ | $s/\lambda^2$ | 5.402 | 3.481 | 1.901 | 0.7471 | 0.2788 |
| | $s''/\lambda^2$ | 681.5 | 238.1 | 59.10 | 7.819 | 1.048 |
| LiH $\perp$ | $s/\lambda^2$ | 6.261 | 4.019 | 2.123 | 0.7816 | 0.2765 |
| | $s''/\lambda^2$ | 361.6 | 153.6 | 46.30 | 7.584 | 1.249 |
| BH $\parallel$ | $s/\lambda^2$ | 5.260 | 3.954 | 2.507 | 1.117 | 0.4362 |
| | $s''/\lambda^2$ | 120.6 | 63.42 | 23.76 | 4.711 | 0.8372 |
| BH $\perp$ | $s/\lambda^2$ | 4.403 | 3.160 | 1.995 | 0.9208 | 0.3739 |
| | $s''/\lambda^2$ | 46.64 | 22.72 | 8.673 | 2.001 | 0.4413 |

| LiH | $\omega$ | $s$ | $s''$ | $\partial\alpha / \partial\omega$ | rel. diff. |
|---|---|---|---|---|---|
| $\parallel$ | 2 | 0.008235 | 0.4842 | 0.4842 | $5 \times 10^{-7}$ |
| | 5 | 0.004650 | 0.1376 | 0.1376 | $3 \times 10^{-7}$ |
| | 12.7 | 0.001855 | 0.01918 | 0.01918 | $3 \times 10^{-7}$ |
| $\perp$ | 2 | 0.009521 | 0.3233 | 0.3233 | $7 \times 10^{-7}$ |
| | 5 | 0.005183 | 0.1081 | 0.1081 | $1 \times 10^{-8}$ |
| | 12.7 | 0.001940 | 0.01861 | 0.01861 | $1 \times 10^{-6}$ |

## S8. Cartesian coordinates

Coordinates (Å) of all molecules. The geometries of BH,[50] $H_2O$ and $CH_4$,[64] butadiene,[66] formaldehyde and ethylene,[65] and *p*-nitroaniline[16] are taken from the cited references.

```
2
H2
H     -0.370700     0.000000     0.000000
H      0.370700     0.000000     0.000000

2
H2, R = 1.449 bohr (Sec. S2)
H      0.000000     0.000000    -0.383389
H      0.000000     0.000000     0.383389

2
HeH+ (charge +1)
He     0.000000     0.000000     0.000000
H      0.775000     0.000000     0.000000

2
LiH
Li     0.000000     0.000000     0.000000
H      1.595000     0.000000     0.000000
```

```
2
BH
B      0.000000     0.000000     0.000000
H      0.000000     0.000000     1.232400

3
H2O
O      0.000000     0.000000     0.117300
H      0.000000     0.757200    -0.469200
H      0.000000    -0.757200    -0.469200

5
CH4
C      0.000000     0.000000     0.000000
H      0.627600     0.627600     0.627600
H     -0.627600    -0.627600     0.627600
H     -0.627600     0.627600    -0.627600
H      0.627600    -0.627600    -0.627600

4
formaldehyde
C      0.000000     0.000000     0.000000
O      0.000000     0.000000     1.204700
H      0.000000     0.936652    -0.577359
H      0.000000    -0.936652    -0.577359

6
ethylene
C      0.000000     0.000000     0.665550
C      0.000000     0.000000    -0.665550
H      0.000000     0.922236     1.228927
H      0.000000    -0.922236     1.228927
H      0.000000     0.922236    -1.228927
H      0.000000    -0.922236    -1.228927

10
s-trans-1,3-butadiene
C     -1.838527     0.119228     0.000000
C     -0.606280    -0.401100     0.000000
C      0.606280     0.401100     0.000000
C      1.838527    -0.119228     0.000000
H     -0.473756    -1.477674     0.000000
H      0.473756     1.477674     0.000000
H     -1.990550     1.190394     0.000000
H     -2.715693    -0.509634     0.000000
H      1.990550    -1.190394     0.000000
H      2.715693     0.509634     0.000000
```

16
p-nitroaniline

| | | | |
|---|---|---|---|
| C | 1.203225 | 0.000000 | -1.423903 |
| C | 1.201264 | 0.000000 | -0.052173 |
| C | 0.000000 | 0.000000 | 0.631185 |
| C | -1.201264 | 0.000000 | -0.052173 |
| C | -1.203225 | 0.000000 | -1.423903 |
| C | 0.000000 | 0.000000 | -2.134658 |
| N | 0.000000 | 0.000000 | -3.493778 |
| N | 0.000000 | 0.000000 | 2.079210 |
| O | 1.050837 | 0.000000 | 2.634967 |
| O | -1.050837 | 0.000000 | 2.634967 |
| H | 2.135385 | 0.000000 | -1.955200 |
| H | 2.121675 | 0.000000 | 0.492421 |
| H | -2.121675 | 0.000000 | 0.492421 |
| H | -2.135385 | 0.000000 | -1.955200 |
| H | -0.846585 | 0.000000 | -4.002625 |
| H | 0.846585 | 0.000000 | -4.002625 |